\documentclass[11pt,a4paper]{article}

\usepackage[a4paper,margin=2.5cm]{geometry}

\usepackage[T1]{fontenc}
\usepackage[utf8]{inputenc}
\usepackage{lmodern}
\usepackage{microtype}

\usepackage{amsmath}
\usepackage{amssymb}
\usepackage{mathtools}
\usepackage{slashed}
\usepackage{bm}
\usepackage{xfrac}

\usepackage{graphicx}
\usepackage{booktabs}
\usepackage{multirow}
\usepackage{siunitx}
\usepackage{subcaption}
\usepackage[font=small,labelfont=bf]{caption}

\usepackage{xcolor}
\usepackage{xspace}
\usepackage{listings}
\usepackage{url}
\usepackage[colorlinks=true,allcolors=blue,breaklinks=true]{hyperref}
\usepackage[capitalise,noabbrev]{cleveref}
\usepackage{enumitem}

\usepackage{authblk}

\newcommand{\Pepper}{\textsc{Pepper}\xspace}
\newcommand{\OpenLoops}{\textsc{OpenLoops}\xspace}
\newcommand{\OL}{\textsc{OL}\xspace}
\newcommand{\PepperOL}{\textsc{Pepper+OpenLoops}\xspace}
\newcommand{\PepperOLshort}{\textsc{Pepper+OL}\xspace}
\newcommand{\Sherpa}{\textsc{Sherpa}\xspace}
\newcommand{\Comix}{\textsc{Comix}\xspace}
\newcommand{\LHAPDF}{\textsc{LHAPDF}\xspace}

\newcommand{\Collier}{\textsc{Collier}\xspace}
\newcommand{\CutTools}{\textsc{CutTools}\xspace}
\newcommand{\Kokkos}{\textsc{Kokkos}\xspace}
\newcommand{\madgraph}{\textsc{MadGraph5\_aMC@NLO}\xspace}
\newcommand{\madgraphseven}{\textsc{MadGraph7}\xspace}

\newcommand{\pySecDec}{\textsc{pySecDec}\xspace}
\newcommand{\QCDLoop}{\textsc{QCDLoop}\xspace}

\newcommand{\ie}{i.e.\xspace}
\newcommand{\eg}{e.g.\xspace}
\newcommand{\cf}{cf.\xspace}

\newcommand{\dd}{\mathrm{d}}

\newcommand{\Tr}{\mathrm{Tr}}

\providecommand{\OneLOop}{\textsc{OneLOop}\xspace}
\providecommand{\FeynArts}{\textsc{FeynArts}\xspace}
\providecommand{\QGraf}{\textsc{Qgraf}\xspace}
\providecommand{\Collier}{\textsc{Collier}\xspace}

\providecommand{\Otter}{\textsc{Otter}\xspace}
\providecommand{\qb}{\bar{q}}

\providecommand{\Db}{\bar{D}}
\providecommand{\hh}{\hat{h}}
\providecommand{\Ncal}{\mathcal{N}}
\providecommand{\Mcal}{\mathcal{M}}
\providecommand{\Acal}{\mathcal{A}}
\providecommand{\Ccal}{\mathcal{C}}
\providecommand{\Ucal}{\mathcal{U}}
\providecommand{\Vcal}{\mathcal{V}}
\providecommand{\Wcal}{\mathcal{W}}
\providecommand{\Kcal}{\mathcal{K}}
\providecommand{\Scal}{\mathcal{S}}

\title{Accelerated loop numerator evaluation for massless QCD
       with \OpenLoops and \Pepper}

\author[a]{Enrico Bothmann}
\author[b]{Christian G\"utschow}
\author[c]{Jonas M.\ Lindert}
\author[a,d]{Yann Zurstrassen\thanks{Corresponding author: \href{mailto:yann.zurstrassen.21@ucl.ac.uk}{\nolinkurl{yann.zurstrassen.21@ucl.ac.uk}}}}

\affil[a]{CERN, IT Department,
          Esplanade des Particules 1, 1211 Geneva 23, Switzerland}
\affil[b]{Centre for Advanced Research Computing, University College London,
          Gower Street, London WC1E~6BT, United Kingdom}
\affil[c]{Department of Physics and Astronomy, University of Sussex,
          Brighton BN1~9QH, United Kingdom}
\affil[d]{Department of Physics and Astronomy, University College London,
          Gower Street, London WC1E~6BT, United Kingdom}

\date{\today}

\begin{document}

\AddToHookNext{shipout/foreground}{%
  \put(\dimexpr 1in+\hoffset+\oddsidemargin+\textwidth\relax,-2.cm){%
    \makebox[0pt][r]{\normalsize\shortstack[r]{MCNET-26-42}}}}

\maketitle

\begin{abstract}
\noindent
The evaluation of one-loop matrix elements is a major computational cost in LHC event generation pipeline, yet established implementations are designed for CPUs. In the original open-loop algorithm, the loop numerator is built by the same fixed sequence of operations at every phase-space point, which makes it naturally suited to GPUs. We port this numerator construction to the portable event generator \Pepper by translating the \OpenLoops amplitude construction into kernels based on the performance-portability library \Kokkos. As a proof of concept, we consider one-loop amplitudes for multi-jet production at the LHC. In addition to a direct port, we develop a memory-optimised variant that exposes additional parallelism. We validate both implementations in detail and verify that they retain the excellent numerical stability of \OpenLoops, including in soft and collinear limits. Depending on the GPU, the memory-optimised numerator construction is up to 420 times faster than \OpenLoops on a single CPU core. The end-to-end speed-up over a single core reaches a factor of 330 when we include the data transfer to the CPU and the contraction with fake tensor integrals but exclude the tensor-integral reduction. The energy consumption per event is reduced by up to a factor of about 8 at node level for the same code.  This work is an important step towards hardware-accelerated NLO and NNLO event generation for the HL-LHC.
\end{abstract}

\vspace{1em}
\noindent\textbf{Keywords:} NLO QCD, one-loop amplitudes, event generation,
GPU, portability.

\thispagestyle{empty}

\clearpage
\setcounter{page}{1}
\tableofcontents   
\clearpage

\section{Introduction}
\label{sec:intro}
Parton-level event generation is one of the most compute-intensive stages of LHC simulation, and its share of the total budget is projected to grow further at the HL-LHC, where the experiments require NLO-accurate samples of unprecedented size and at high final-state multiplicities~\cite{ATLAS:2020pnm,CERN-LHCC-2022-005,ATLAS:2025ugl,CMS:2026CDR,HSFPhysicsEventGeneratorWG:2020gxw,HSFPhysicsEventGeneratorWG:2021xti,HEPSoftwareFoundation:2020daq}.
For such samples the evaluation of one-loop matrix elements takes up a significant part of the generation time, the other main contributions being the subtracted real-emission part and leading-order contributions at high multiplicity~\cite{Bothmann:2022thx,Bothmann:2023ozs}. Numerical unitarity~\cite{Ellis:2007br,Giele:2008ve} and integrand-reduction methods~\cite{Ossola:2006us,vanHameren:2009dr} together with automated one-loop generators~\cite{Cascioli:2011va,Hirschi:2011pa, Actis:2012qn,Buccioni:2019sur} have made one-loop computations automatic and widely available, but their cost per phase-space point remains high, and the original implementations primarily target sequential execution on a single CPU core.
 
Currently, the computing landscape is shifting towards heterogeneous architectures, with high-performance computing centres providing a growing fraction of their capacity through GPUs. For tree-level matrix elements it has been shown that colour-summed, recursion-based amplitude evaluation~\cite{Berends:1987me} parallelised over phase-space points maps efficiently onto GPUs~\cite{Bothmann:2021nch}, leading to the portable event generator \Pepper~\cite{Bothmann:2023gew}. A parallelisation effort within \madgraph and now \madgraphseven~\cite{Valassi:2021ljk,Hageboeck:2023blb,Hagebock:2025jyk,argyropoulos2026physicssimulationmadgraph7} has reached similar conclusions. GPUs have also been used for the numerical evaluation of multi-loop integrals and amplitudes with \pySecDec~\cite{Borowka:2018goh,Heinrich:2023til}. Extending the parallelisation over phase-space points to one-loop amplitudes is the natural next step, but is considerably less straightforward than at tree level. While the scalar master integrals have recently been made available on GPUs through a \Kokkos port of \QCDLoop~\cite{Barik:2026twt}, the numerically stable reduction of one-loop tensor integrals to these scalar master integrals relies on kinematics-dependent branching, numerical rescue systems and, for some phase-space points, quadruple-precision arithmetic, none of which is well suited to accelerators.

In this work we exploit the fact that, in the original open-loop algorithm~\cite{Cascioli:2011va} as implemented in \OpenLoops~\cite{Buccioni:2019sur}, the construction of the loop numerator and its reduction are strictly separated phases that communicate only through a set of tensor coefficients. The numerator recursion is a fixed sequence of double-precision tensor operations, identical for every phase-space point, and therefore well suited to parallel execution. We port this phase of \OpenLoops to the C++ \Pepper framework, in an implementation we refer to as \PepperOL, abbreviated to \PepperOLshort. A code generator translates the process-specific \OpenLoops sources into \Kokkos~\cite{CarterEdwards20143202,Trott:2021arv} kernels, while the process-independent \OpenLoops routines are ported individually, preserving their interfaces and internal structure. We first construct a native port that preserves the original sequence of operations and provides a baseline for numerical validation. We then optimise tensor storage, kernel scheduling and memory reuse, and assess the effect of these changes on both accuracy and performance. Tensor-integral reduction is outside the scope of the port and is intended to remain on the CPU. For this proof of principle, we use fake tensor integrals: they allow us to test the numerator calculation and to measure the cost of transferring its output to the host and contracting it with the tensor integrals, without invoking a reduction library. We compare the numerator throughput and end-to-end benchmark timings on CPUs and on NVIDIA and AMD GPUs. We also measure the duration and energy consumption per event for CPU-only and GPU-accelerated configurations on a dedicated node. 
 
In this paper we consider massless QCD processes with up to six external partons, \ie the one-loop corrections to hadronic two-, three- and four-jet production. The corresponding construction involves only a small set of building blocks, namely massless quark, gluon and ghost propagators and the QCD vertices, which makes these processes a well-defined and self-contained first target for the porting pipeline. At the same time they exhibit the full complexity of the numerator construction phase. Purely gluonic loops reach the maximal tensor rank $R=N$, \ie rank-six hexagons for $gg\to gggg$. The number of loop diagrams and of independent helicity and colour structures grows rapidly with the multiplicity. The resulting tensor coefficients are therefore among the largest data structures that need to be exchanged between accelerator and host in a one-loop calculation at a given multiplicity. Multijet production provides a demanding test of the numerator construction phase. The extension to the full Standard Model, including massive particles and electroweak corrections, is ongoing and will be presented in a future publication.

We find that the improved implementation agrees with \OpenLoops at the level of double-precision rounding, including in the soft and collinear limits, and that on a single GPU it evaluates the numerators faster than \OpenLoops on a full CPU socket. On a node with 48 CPU cores, using a single A100 reduces the energy per event by a factor of up to 7.6 compared with running \PepperOLshort on all 48 cores, and combining both GPUs with the remaining cores yields the highest throughput for all processes.

The paper is organised as follows.  \Cref{sec:theory} sets up the notation and recalls the structure of one-loop amplitudes in \OpenLoops, identifying the numerator phase as the target for acceleration. \Cref{sec:native} describes a native port that reproduces the \OpenLoops algorithm operation by operation and serves as a thoroughly validated baseline. \Cref{sec:accelerated} describes and validates an improved implementation built from this baseline. In \cref{sec:performance} we present performance measurements for both implementations and energy measurements for the improved one. We conclude in \cref{sec:conclusions}. 

\section{One-loop amplitudes in \texorpdfstring{\OpenLoops}{OpenLoops}}
\label{sec:theory}
In this section we recall the structure of one-loop scattering amplitudes as they are constructed in \OpenLoops, following the notation of Ref.~\cite{Buccioni:2019sur}. We restrict ourselves to the original open-loop algorithm~\cite{Cascioli:2011va}, in which the recursive construction of loop numerators and their reduction to master integrals are two strictly separated phases. This is the variant implemented throughout in \OpenLoops~1 and still used for loop-induced processes in \OpenLoops~2, and it is the variant whose numerator construction phase we parallelise here in \PepperOLshort.

The on-the-fly reduction method~\cite{Buccioni:2017yxi}, which interleaves  dressing and reduction steps and is the default for tree--loop interferences in \OpenLoops~2, is not considered here. The purpose of this section is to identify the individual building blocks of a one-loop calculation in \OpenLoops and to fix the data structures on which the numerator recursion operates.  In this way we detail the part of the calculation that can be performed in pure double precision without any kinematics-dependent branching and is therefore amenable to parallel acceleration. The tensor-integral reduction remains as a separate building block to be evaluated with libraries such as \Collier~\cite{Denner:2016kdg} or the upcoming \Otter reduction library which will be published as part of \OpenLoops~3~\cite{ol3paper}.
\subsection{Scattering amplitudes and probability densities}
\label{sec:theory:densities}
The quantity of interest here is the colour- and helicity-summed scattering probability density associated with the tree--loop interference
\begin{equation}
  \label{eq:W01}
  \Wcal_{01} = 2\,\mathrm{Re}\,\langle \Mcal_0 | \Mcal_1 \rangle
   = \frac{1}{N_{\mathrm{hcs}}} \sum_{\mathrm{hel}} \sum_{\mathrm{col}}
     2\,\mathrm{Re}\big[\Mcal_0^*\, \Mcal_1\big]
\end{equation}
of the Born amplitude $\Mcal_0$ and the one-loop amplitude $\Mcal_1$ of a given partonic process, which enters the virtual part of an NLO calculation. The factor $N_{\mathrm{hcs}}$ accounts for the average over the helicities and colours of the initial-state particles and for the symmetry factors of identical final-state particles~\cite{Buccioni:2019sur}. The squared tree contribution $\Wcal_{00}=\langle \Mcal_0|\Mcal_0\rangle$ will also be used as a reference scale in the numerical validation. The squared one-loop contribution $\Wcal_{11}=\langle \Mcal_1|\Mcal_1\rangle$, relevant to loop-induced processes and NNLO applications, is not considered here.

In \OpenLoops, the $\Mcal_0$ and $\Mcal_1$ matrix elements are computed in terms of Feynman diagrams, starting from diagram structures generated with \FeynArts~\cite{Hahn:2000kx} or \QGraf~\cite{Nogueira:1991ex}. For a given helicity configuration $h$ of the external particles, each tree ($L=0$) or one-loop ($L=1$) diagram $I$ contributes to the product $\Ccal(I)\,\Acal_L(I,h)$ of a colour factor and a colour-stripped amplitude.\footnote{Contributions of the quartic gluon vertex, which contains three colour structures, are split accordingly and treated as separate diagrams.} Each colour factor is decomposed into a fixed colour basis $\{\Ccal_i\}$ of the process,
\begin{equation}
  \label{eq:colourbasis}
  \Ccal(I) = \sum_i a_i(I)\,\Ccal_i\,,
\end{equation}
so that the amplitudes become vectors in colour space,
\begin{equation}
  \label{eq:colourvector}
  \Mcal_L(h) = \sum_i \Ccal_i\,\Acal_L^{(i)}(h)\,,
  \qquad
  \Acal_L^{(i)}(h) = \sum_{I\in\Omega_L} a_i(I)\,\Acal_L(I,h)\,,
\end{equation}
where $\Omega_L$ is the set of all $L$-loop diagrams. The colour sums in interferences such as \eqref{eq:W01} then reduce to contractions with the colour-interference matrix
\begin{equation}
  \label{eq:Kij}
  \Kcal_{ij} = \sum_{\mathrm{col}} \Ccal_i^\dagger\,\Ccal_j\,.
\end{equation}
The colour algebra is thus entirely process-dependent but kinematics-independent, and is carried out once at process-generation time. The remaining, and by far dominant, part of the calculation at a given phase-space point is the construction of the colour-stripped amplitudes $\Acal_L(I,h)$, on which we focus in the following.
\subsection{Tree amplitudes}
\label{sec:theory:tree}

Following Sec.~2.2 of Ref.~\cite{Buccioni:2019sur}, we evaluate a colour-stripped tree diagram by cutting it at one propagator into two subtrees and contracting their open indices,
\begin{equation}
  \label{eq:treecut}
  \Acal_0(I,h)
  = w^{\sigma_a}_a(k_a,h_a)\,\delta_{\sigma_a\sigma_b}\,
    \widetilde{w}^{\sigma_b}_b(k_b,h_b)\,,
\end{equation}
where $k_a=-k_b$ are the momenta and $\sigma_a,\sigma_b$ the spinor or Lorentz indices of the two subtrees, and $h_a,h_b$ are the helicity configurations of the external particles they contain. The cut propagator is included in $w_a$ only, as indicated by the tilde on $\widetilde{w}_b$. The subtrees are built recursively, starting from the external wave functions and merging two subtrees at a time into a larger one,
\begin{equation}
  \label{eq:treerec}
  w^{\sigma_a}_a(k_a,h_a)
  = \frac{X^{\sigma_a}_{\sigma_b\sigma_c}(k_b,k_c)}{k_a^2 - m_a^2}\,
    w^{\sigma_b}_b(k_b,h_b)\,w^{\sigma_c}_c(k_c,h_c)\,.
\end{equation}
The tensor $X^{\sigma_a}_{\sigma_b\sigma_c}$ combines the vertex that joins the three lines with the numerator of the propagator of $w_a$, and quartic vertices are handled by an analogous step that merges three subtrees. In massless QCD the vertices involved are the colour-stripped quark--gluon, triple-gluon and quartic-gluon vertices, and all propagator denominators reduce to $k_a^2$. Each step is evaluated for all independent helicity configurations $h_b,h_c$, and a subtree that appears in several diagrams is computed only once and then reused.

Besides the Born amplitude, the tree recursion \eqref{eq:treerec} delivers the external subtrees $w_i$ that are attached to the loop in the one-loop construction of \cref{sec:theory:oneloop}.
\subsection{One-loop amplitudes and open loops}
\label{sec:theory:oneloop}
Following Sec.~2.3 of Ref.~\cite{Buccioni:2019sur}, we summarise the construction of one-loop amplitudes in \OpenLoops. For $L=1$, the diagram sum in \eqref{eq:colourvector} runs over genuine loop diagrams, whose numerators are evaluated in four dimensions. It yields the part $\Mcal_{1,\mathrm{4D}}$ of the renormalised one-loop amplitude, which is supplemented by two further contributions,
\begin{equation}
  \label{eq:M1split}
  \Mcal_1(h) = \Mcal_{1,\mathrm{4D}}(h) + \Mcal_{1,R_2}(h) + \Mcal_{1,\mathrm{CT}}(h)\,.
\end{equation}
The rational term $\Mcal_{1,R_2}$ accounts for the $(D-4)$-dimensional part of the loop numerator and is obtained from dedicated $R_2$ Feynman rules~\cite{Ossola:2008xq,Draggiotis:2009yb}, while $\Mcal_{1,\mathrm{CT}}$ contains the UV counterterms. Both are built from tree-like diagrams with special vertices and are cheap to evaluate, so that the cost of a one-loop calculation is dominated by $\Mcal_{1,\mathrm{4D}}$.

A colour-stripped one-loop diagram $I_N$ with $N$ loop propagators reads
\begin{equation}
  \label{eq:loopdiag}
  \Acal_1(I_N,h)
  = \int \dd^D\qb\;
    \frac{\Tr\big[\Ncal(I_N,q,h)\big]}{\Db_0\Db_1\cdots\Db_{N-1}}\,,
  \qquad
  \Db_i(\qb) = (\qb+p_i)^2 - m_i^2\,.
\end{equation}
Barred symbols denote $D$-dimensional quantities, and $q$ is the four-dimensional part of the loop momentum $\qb$, on which the numerator $\Ncal$ depends. The trace closes the chain of spinor or Lorentz indices around the loop. In the massless QCD processes studied here, all $m_i$ vanish, and the $p_i$ are sums of external momenta.

Cutting the loop open at one of its propagators turns the numerator into a chain of $N$ loop segments,
\begin{equation}
  \label{eq:segprod}
  \big[\Ncal(q,h)\big]^{\beta_N}_{\beta_0}
  = \big[\Scal_1(q,h_1)\big]^{\beta_1}_{\beta_0}\,
    \big[\Scal_2(q,h_2)\big]^{\beta_2}_{\beta_1}\cdots
    \big[\Scal_N(q,h_N)\big]^{\beta_N}_{\beta_{N-1}}\,,
\end{equation}
where $\beta_0$ and $\beta_N$ are the indices of the cut propagator. Each segment comprises a loop vertex, the subtree $w_i$ that enters the loop at this vertex, and the subsequent loop propagator. If the subtree is attached through a triple vertex, the segment takes the form
\begin{equation}
  \label{eq:segment}
  \big[\Scal_i(q,h_i)\big]^{\beta_i}_{\beta_{i-1}}
  = \Big\{
      \big[Y^{i}_{\sigma_i}\big]^{\beta_i}_{\beta_{i-1}}
    + \big[Z^{i}_{\nu;\sigma_i}\big]^{\beta_i}_{\beta_{i-1}}\,q^\nu
    \Big\}\,
    w^{\sigma_i}_i(k_i,h_i)\,,
\end{equation}
where $w_i$ is obtained from the tree recursion \eqref{eq:treerec}. A segment is thus at most linear in $q$, with coefficients $Y$ and $Z$ that depend only on the external kinematics, and segments with quartic vertices have an analogous structure. In massless QCD, the loop propagators are quarks, gluons or ghosts, so that each $\beta_i$ runs over four Dirac indices, four Lorentz indices, or a single value, respectively, and only a small number of segment types occurs.

The numerator is built up by multiplying the segments one at a time,
\begin{equation}
  \label{eq:dressing}
  \Ncal_k(q,\hh_k) = \Ncal_{k-1}(q,\hh_{k-1})\,\Scal_k(q,h_k)\,,
  \qquad k = 1,\dots,N,
\end{equation}
starting from the initial condition $\Ncal_0=1$. Here, $h_k$ denotes the helicities of the external particles in the subtree of the $k$-th segment, and $\hh_k$ those of all external particles attached to the first $k$ segments. The partially dressed numerator
\begin{equation}
  \label{eq:openloop}
  \Ncal_k(q,\hh_k) = \prod_{i=1}^{k} \Scal_i(q,h_i)
\end{equation}
is called an \emph{open loop}. It carries the open indices $\beta_0$ and $\beta_k$, and remains a function of $q$. Since each segment is at most linear in $q$, the open loop $\Ncal_k$ is a polynomial of rank $R\le k$,
\begin{equation}
  \label{eq:tensorcoeff}
  \Ncal_k(q,\hh_k)
  = \sum_{r=0}^{R} \Ncal^{(k)}_{\mu_1\ldots\mu_r}(\hh_k)\,
    q^{\mu_1}\cdots q^{\mu_r}\,,
\end{equation}
and the dressing steps act directly on its tensor coefficients $\Ncal^{(k)}_{\mu_1\ldots\mu_r}$. For the full numerator of an $N$-point diagram in a renormalisable theory, the rank satisfied $R \le N$. The number of independent symmetric tensor coefficients up to rank $R$ is
\begin{equation}
  \label{eq:ntcoeff}
  N_{\mathrm{tcoeff}}(R) = \binom{R+4}{4}\,,
\end{equation}
\ie $1, 5, 15, 35, 70, 126, 210$ for $R=0,\ldots,6$, and an open loop holds this many coefficients for each value of its two open indices and each helicity configuration $\hh_k$. This rapid growth drives both the run time and the memory footprint of the numerator recursion at high multiplicities. At the same time, it makes the recursion well suited for parallelisation: each dressing step is a dense contraction of tensor coefficients with a segment \eqref{eq:segment}, whose control flow does not depend on the kinematics and whose operation count is fixed at process-generation time.
\subsection{Tree--loop interference: the parent--child algorithm}
\label{sec:theory:interference}
Following Sec.~2.5.1 of Ref.~\cite{Buccioni:2019sur}, the contribution of $\Mcal_{1,\mathrm{4D}}$ to the tree--loop interference \eqref{eq:W01} is assembled from open loops as follows. Since colour factorises at the level of individual loop diagrams, $\Mcal_1(I,h)=\Ccal(I)\,\Acal_1(I,h)$, the colour-summed interference of a loop diagram with the Born amplitude reduces to the product of the colour-stripped loop amplitude $\Acal_1(I,h)$ and the colour-summed interference factor
\begin{equation}
  \label{eq:U0}
  \Ucal_0(I,h)
  = 2\sum_{\mathrm{col}} \Mcal_0^*(h)\,\Ccal(I)
  = 2\sum_{i,j} \big[\Acal_0^{(i)}(h)\big]^*\,\Kcal_{ij}\,a_j(I)\,,
\end{equation}
with $a_j(I)$, $\Acal_0^{(i)}(h)$ and $\Kcal_{ij}$ as defined in \eqref{eq:colourbasis}--\eqref{eq:Kij}. For each $N$-point diagram the numerator is built through $N$ dressing steps \eqref{eq:dressing}, where open loops shared between a ``parent'' $N$-point diagram and a ``child'' $(N-1)$-point diagram are computed only once. \emph{Cutting rules} fix the cut propagator and dressing direction so as to maximise such parent--child matching~\cite{Cascioli:2011va}. After the last step the trace is taken, the result is multiplied by $\Ucal_0(I_N,h)$, and helicity sums and sums over the set $\Omega_N(t)$ of diagrams sharing the same topology $t=\{D_0,\ldots,D_{N-1}\}$ yield a single
numerator per topology,
\begin{equation}
  \label{eq:Vtopo}
  \Vcal(t,q) = \sum_h \sum_{I_N\in\Omega_N(t)}
    \Ucal_0(I_N,h)\,\Tr\big[\Ncal(I_N,q,h)\big]\,,
\end{equation}
and the corresponding loop integral
\begin{equation}
  \label{eq:W01topo}
  \Wcal_{01}(t) = \int \dd^D\qb\;
  \frac{\Vcal(t,q)}{\Db_0\Db_1\cdots\Db_{N-1}}
\end{equation}
is reduced to master integrals as described in \cref{sec:theory:reduction}. Summing over topologies and taking the real part gives the contribution of the four-dimensional loop numerators to the tree-loop interference,
\begin{equation}
 	\Wcal_\mathrm{01}=\frac{1}{N_{\mathrm{hcs}}} \sum\limits_t \mathrm{Re}\,\Wcal_{01}(t)\,.
\end{equation}
Strictly speaking, the complete $\Wcal_{01}$ also includes the Born interferences with $\Mcal_{1,R_2}$ and $\Mcal_{1,\mathrm{CT}}$ in~\eqref{eq:M1split}. In what follows, we omit these terms from $\Wcal_{01}$ because they are not included in our validation.

All of the above is carried out at the level of open-loop tensor coefficients: \eqref{eq:Vtopo} is a polynomial in $q$ of the form \eqref{eq:tensorcoeff}, and the output of the numerator phase for a given phase-space point is the set of helicity- and colour-summed coefficients $\Vcal_{\mu_1\ldots\mu_r}(t)$ for all topologies $t$. This set, which depends on the external kinematics only through the subtrees $w_i$ and the segment coefficients $Y,Z$, is the only quantity passed from the numerator phase to the reduction phase.
\subsection{Reduction to master integrals and numerical stability}
\label{sec:theory:reduction}
In the original open-loop algorithm, the reduction to scalar integrals takes place \emph{a posteriori}, \ie once the dressing recursion is complete, and is delegated to external libraries. By default, the tensor integrals
\begin{equation}
  \label{eq:tensorint}
  T^{\mu_1\cdots\mu_R}_N
  = \int \dd^D\qb\;
    \frac{q^{\mu_1}\cdots q^{\mu_R}}{\Db_0\Db_1\cdots\Db_{N-1}}\,,
\end{equation}
are computed with \Collier~\cite{Denner:2016kdg}, which reduces them with the Denner--Dittmaier techniques~\cite{Denner:2002ii,Denner:2005nn} and evaluates the scalar integrals with the methods of Ref.~\cite{Denner:2010tr}. In terms of \eqref{eq:tensorint}, the contribution of a topology $t$ to the virtual density reads
\begin{equation}
  \label{eq:W01tensor}
  \Wcal_{01}(t) = \sum_{r=0}^{R} \Vcal_{\mu_1\ldots\mu_r}(t)\,
                  T^{\mu_1\cdots\mu_r}_N\,,
\end{equation}
where the tensor integrals depend only on the loop denominators, \ie on the internal masses and external momenta, and are therefore evaluated once per topology, while the numerator coefficients carry all the process and helicity dependence. As an alternative, \CutTools~\cite{Ossola:2007ax} provides an integrand-level reduction based on the OPP method~\cite{Ossola:2006us}, with scalar integrals from \OneLOop~\cite{vanHameren:2010cp}.
 
In exceptional phase-space regions, the reduction to scalar integrals becomes numerically unstable. In the original open-loop algorithm, these instabilities are addressed by specialised reduction methods and a precision-rescue system. \Collier cures them in double precision (dp) by means of kinematics-dependent expansions in small Gram determinants and alternative reduction methods~\cite{Denner:2002ii,Denner:2005nn}, applied in a fully automated way. On top of this, \OpenLoops monitors the stability of tree--loop interferences with an automated rescue system~\cite{Buccioni:2019sur}, which ultimately re-evaluates unstable phase-space points in quadruple precision (qp) using \CutTools and \OneLOop. This qp re-evaluation at the integrand level requires a qp representation of the loop numerators as well. In \OpenLoops~2, numerical stability was improved significantly by the on-the-fly reduction method~\cite{Buccioni:2017yxi}, which interleaves reduction and dressing steps and thereby gives up the separation between numerator construction and reduction.

The new tensor-integral library \Otter within \OpenLoops 3~\cite{ol3paper} implements the on-the-fly reduction methods. It thus retains the numerical stability of \OpenLoops~2 while restoring the factorisation between numerator construction and tensor integrals, so that the numerator phase can again be treated as a self-contained dp computation. Like \Collier, however, \Otter relies on kinematics-dependent branching, \eg in the choice of reduction formulae and Gram-determinant expansions, and on stability tests that trigger targeted qp rescue steps. On a GPU, where many phase-space points are processed in lockstep, such branching leads to thread divergence and serialisation, and qp arithmetic is not natively supported and can only be emulated at a large cost. The reduction phase is therefore currently best left on the CPU, where tensor-integral reduction with \Otter within \OpenLoops 3 offers significant speed-ups with respect to \Collier.
 
The numerator recursion of \cref{sec:theory:oneloop,sec:theory:interference}, in contrast, introduces no Gram-determinant denominators. It is a fixed sequence of multiplications and additions of double-precision (dp) complex numbers built from external wave functions and momenta, with an operation count and memory layout that are known at process-generation time and identical for every phase-space point. Floating-point cancellation can still occur in this calculation, so its stability must be assessed numerically. In this paper we focus exclusively on this numerator phase. Its output, the tensor coefficients $\Vcal_{\mu_1\ldots\mu_r}(t)$ of \cref{sec:theory:interference}, has a size per phase-space point that is fixed by \eqref{eq:ntcoeff} and the number of topologies, and in an accelerated implementation it must be transferred from device to host before the reduction can proceed.
 
To obtain a realistic estimate of the cost of the device-to-host transfer and of the subsequent contraction \eqref{eq:W01tensor}, without introducing the kinematics-dependent run time and qp re-evaluations of an actual reduction library, we replace the tensor integrals \eqref{eq:tensorint} by the \emph{fake tensor integrals} provided by \OpenLoops for testing purposes. These are obtained by dropping the loop integration altogether and evaluating the integrand at a fixed, arbitrary loop momentum $q_\ast$,
\begin{equation}
  \label{eq:fakeTI}
  T^{\mu_1\cdots\mu_r}_N \;\to\;
  \widetilde{T}^{\mu_1\cdots\mu_r}_N
  = \frac{q_\ast^{\mu_1}\cdots q_\ast^{\mu_r}}
         {D_0(q_\ast)\,D_1(q_\ast)\cdots D_{N-1}(q_\ast)}\,,
  \qquad
  D_i(q_\ast) = (q_\ast+p_i)^2 - m_i^2\,,
\end{equation}
\ie the direct product of $q_\ast$ with itself up to rank $r$, divided by the product of the four-dimensional loop denominators of the topology at hand. The same fixed $q_\ast$ is used for all topologies and phase-space points. The objects \eqref{eq:fakeTI} have the same rank, symmetry and storage layout as the true tensor integrals, so that the contraction
\begin{equation}
  \label{eq:W01fake}
  \widetilde{\Wcal}_{01}(t)
  = \sum_{r=0}^{R} \Vcal_{\mu_1\ldots\mu_r}(t)\,
    \widetilde{T}^{\mu_1\cdots\mu_r}_N
  = \frac{\Vcal(t,q_\ast)}{D_0(q_\ast)\cdots D_{N-1}(q_\ast)}
\end{equation}
performs the same number of complex operations on the same data as \eqref{eq:W01tensor}, but with a deterministic cost. The result is simply the loop integrand \eqref{eq:W01topo} evaluated at $\qb\to q_\ast$. This quantity has no physical meaning; it merely ensures that the full set of tensor coefficients is produced, copied to the host and contracted, as in a production run. In this way, the end-to-end timings of \cref{sec:performance} include the device-to-host copy of the tensor coefficients and the final contraction, and not just the numerator recursion in isolation. Since \eqref{eq:W01fake} is a rational function of the external momenta and $q_\ast$, it also provides a convenient, reduction-free check of the tensor coefficients, on which the validation in \cref{sec:native:validation,sec:accelerated:validation} relies.
\subsection{Building blocks}
\label{sec:theory:blocks}
In summary, the evaluation of the full tree--loop interference at a single phase-space point in the original open-loop algorithm consists of the following steps, which we refer to throughout the paper:
\begin{enumerate}[label=(\alph*)]
  \item \emph{external wave functions and subtrees:} the tree recursion \eqref{eq:treerec} for all subtrees $w_i(k_i,h_i)$ that enter either the Born amplitude or a loop segment, for all helicity configurations,
  \item \emph{Born amplitude and colour interference factors:} $\Acal_0^{(i)}(h)$ from \eqref{eq:treecut} and \eqref{eq:colourvector}, and $\Ucal_0(I_N,h)$ from \eqref{eq:U0}, using the process-dependent constants $a_j(I)$ and $\Kcal_{ij}$,
  \item \emph{loop segments:} the coefficients $Y^i_{\sigma_i}$ and $Z^i_{\nu;\sigma_i}$ in \eqref{eq:segment}, contracted with the subtrees $w_i$,
  \item \emph{numerator recursion:} the dressing steps \eqref{eq:dressing} at the level of tensor coefficients, organised along parent--child relations, followed by closing the trace, multiplication with $\Ucal_0$, and the helicity and diagram sums \eqref{eq:Vtopo},
  \item \emph{reduction:} the evaluation of the tensor integrals \eqref{eq:tensorint} and the contraction \eqref{eq:W01tensor},
  \item \emph{counterterms:} $\Mcal_{1,R_2}$ and $\Mcal_{1,\mathrm{CT}}$ in \eqref{eq:M1split}, computed as tree-like objects and interfered with the Born amplitude.
\end{enumerate}
Steps (a)--(d) and (f) are pure dp arithmetic with a kinematics-independent control flow, and for the multi-leg massless QCD processes considered here step (d) dominates the run time. Step~(e) is the only place where control flow depends on the kinematics of the individual phase-space point and where qp may be required; with \Otter, any qp rescue is confined to this step.
\section{Native accelerated implementation}
\label{sec:native}
The native implementation is a direct port of the \OpenLoops Fortran\,90 code for the original open-loop algorithm reviewed in \cref{sec:theory} to C++, within the \Pepper framework. Its purpose is to provide a baseline that reproduces \OpenLoops operation by operation, such that it can be validated down to the level of floating-point rounding before any hardware-specific optimisation is introduced (\cref{sec:accelerated}). Therefore, we retain the precise structure of the Fortran\,90 code. The sequence of operations, the organisation of the numerator recursion along parent--child relations (\cref{sec:theory:interference}), and the layout of the intermediate data structures are left unchanged. The only new ingredient is the parallelisation over phase-space points, which we describe in \cref{sec:native:algorithm} and validate in \cref{sec:native:validation}.
\subsection{Algorithm}
\label{sec:native:algorithm}
In our approach, \OpenLoops provides the structure of the numerical computation. For each partonic process this consists of auto-generated Fortran\,90 sources. They encode the loop diagrams $I_N$ and their topologies $t$, the colour algebra, \ie the colour coefficients $a_i(I)$ of \eqref{eq:colourbasis} and the colour-interference matrix $\Kcal_{ij}$ of \eqref{eq:Kij}, the sequence of wave-function, vertex and loop-vertex calls that realises the recursions \eqref{eq:treerec} and \eqref{eq:dressing}, and the summation of the tensor coefficients into \eqref{eq:Vtopo}. The process-specific source code is complemented by process-independent \OpenLoops numerical routines for external wave functions, tree vertices (the tensors $X$ of \eqref{eq:treerec}), loop vertices (the segments \eqref{eq:segment}), propagators, and the bookkeeping of the symmetric tensor coefficients \eqref{eq:tensorcoeff}.

In the C++ port of this structure, \Pepper provides the execution framework, \ie event batching, phase-space and helicity handling, device storage, kernel dispatch, and host--device transfers. The process-specific Fortran\,90 sources are translated statement by statement into C++ for \Pepper by a custom code generator, \texttt{pepper-codegen}, while we port the library routines individually, preserving their interfaces and internal structure. In the future, the \OpenLoops process generator will produce the process-specific C++ code directly. Only the double-precision version of the Fortran\,90 code is ported. Through the performance-portability library \Kokkos, the same C++ source compiles for the CUDA (NVIDIA GPUs), HIP (AMD GPUs) and host (CPU) backends,\footnote{\Pepper v1.15.0 also supports SIMD execution on CPUs through \Kokkos; extending this support to \PepperOL is planned. This is, however, beyond the scope of this study.} and the host build serves as a CPU baseline, alongside the original Fortran\,90 implementation of \OpenLoops. We refer to the hardware that executes the kernels as the device; for the host backend, device and host coincide.

Since different phase-space points are mutually independent, they can be evaluated in parallel. In the following, we refer to a single phase-space point evaluation as an event. We use the event index within a batch of events as the sole parallelisation dimension. Thus, each array of the original Fortran\,90 code structure acquires an additional event index, and each operation that the code performs for a single phase-space point is executed inside a \Kokkos kernel that processes all events of the batch. The backend determines how the events are distributed over the hardware and how the arrays are laid out in memory. On GPUs, one thread processes one event, and the event index runs fastest in memory, so that neighbouring threads access neighbouring addresses and their memory accesses are coalesced. All threads thus execute the same instruction stream, namely the original operation sequence for their own phase-space point, identical to the Fortran\,90 code. As discussed in \cref{sec:theory:reduction,sec:theory:blocks}, steps (a)--(d) involve no kinematics-dependent branching, so the dressing recursion does not introduce divergence through kinematics-dependent choices of reduction formulae. On the host, each kernel instead processes the events one after the other, and the event index runs slowest in memory, so that all data for an event are contiguous.

We now describe the data structures of the native implementation. Each is allocated in device memory for every event of the batch. The open loops $\Ncal_k$ of \eqref{eq:openloop} are stored in terms of their tensor coefficients~\eqref{eq:tensorcoeff} and grouped by their tensor rank $R$, \ie the highest power of $q$ in \eqref{eq:tensorcoeff}. For each $R$ we allocate one open-loop array of shape $4\times N_{\mathrm{tcoeff}}(R)\times 4\times n_{\mathrm{slot}}(R)$, where $N_{\mathrm{tcoeff}}(R)$ is the number of independent symmetric tensor coefficients up to rank $R$, \cf \eqref{eq:ntcoeff}. The two indices of dimension four carry the open indices $\beta_0$ and $\beta_k$ of \eqref{eq:openloop}, which run over the four Dirac indices of a quark line or the four Lorentz indices of a gluon line (\cref{sec:theory:oneloop}), and the same shape is used for all types of loop lines, including scalar/ghost lines, for which only one component of each open index is used. The last index labels the slots, \ie the storage positions of the individual open loops of rank $R$. The number of slots $n_{\mathrm{slot}}(R)$ is the number of distinct open loops of rank $R$ in the recursion of the process. It is fixed at process-generation time by the parent--child structure, and ranges from $\mathcal{O}(1)$ for the lowest rank of the simplest processes to $\mathcal{O}(1000)$ for the highest rank of high-multiplicity processes. Closed loops are the tensor coefficients of the traced numerator $\Tr[\Ncal(I_N,q,h)]$ of \eqref{eq:loopdiag} of individual diagrams $I_N$, which carry no open indices. They are stored for each rank $R$ in a closed-loop array of shape $N_{\mathrm{tcoeff}}(R)\times n_{\mathrm{close}}(R)$, where $n_{\mathrm{close}}(R)$ is the number of diagrams with a closed loop of rank $R$, \ie the number of loop-closing steps described below, and ranges from $\mathcal{O}(10)$ to $\mathcal{O}(1000)$. Finally, for each number $N$ of loop propagators the array $T^{\mathrm{sum}}_N$, of shape $N_{\mathrm{tcoeff}}(N)\times n_{\mathrm{top}}(N)$, holds the helicity-, colour- and diagram-summed coefficients $\Vcal_{\mu_1\ldots\mu_r}(t)$, $r\le N$, of \eqref{eq:Vtopo} for all $n_{\mathrm{top}}(N)$ topologies $t$ with $N$ loop propagators.

The sum over helicity configurations $h$ in \eqref{eq:Vtopo} is kept as an outer loop, which is always executed sequentially on the host, independent of the backend. Before this loop, the arrays $T^{\mathrm{sum}}_N$ are allocated on the device and set to zero. In each helicity iteration, the external subtrees $w_i$ are first computed via the tree recursion \eqref{eq:treerec}, and from them the colour components $\Acal_0^{(i)}(h)$ of the Born amplitude \eqref{eq:colourvector} via \eqref{eq:treecut}, corresponding to step (a) and the first part of step (b) of \cref{sec:theory:blocks}. The open-loop arrays are then cleared, and the rank-zero open loop is set to the initial condition $\Ncal_0=1$ of \eqref{eq:dressing}. The numerator recursion and the assembly of \eqref{eq:Vtopo} are then carried out by two sets of kernels, which together implement step (d) of \cref{sec:theory:blocks}.

The first set of kernels, \texttt{g\_tensor\_kernel}, executes the dressing steps \eqref{eq:dressing} in the same order in which they appear in the generated Fortran\,90 code. Each dressing step is the C++ counterpart of an \OpenLoops loop-vertex routine, which multiplies an open loop by one segment $\Scal_k$ of \eqref{eq:segment}, \ie with a loop vertex, the subtree $w_k$ attached to it, and the adjacent loop propagator. It reads the open loop $\Ncal_{k-1}$, of rank $R$, from its slot, together with $w_k$ and the momenta of $w_k$ and of the adjacent loop propagator, and writes the resulting open loop $\Ncal_k$, of rank $R$ or $R+1$, into a slot of its own. The segment $\Scal_k$ itself is never stored. Its coefficients $Y^k$ and $Z^k$ enter only through the loop-vertex routine, which applies the vertex and the adjacent loop propagator directly to the open-loop tensor coefficients, so that step (c) of \cref{sec:theory:blocks} is part of each dressing step. Open loops that are shared between parent and child diagrams are computed once and read from the same slot by all diagrams that contain them, exactly as in \OpenLoops. The last dressing step of each diagram, which would yield $\Ncal_N$, is instead performed by a dedicated closing routine that combines it with the trace over $\beta_0$ and $\beta_N$ in \eqref{eq:loopdiag} and writes the resulting closed loop into the closed-loop array. We refer to this combined operation as a loop-closing step. Since the number of dressing steps grows rapidly with the multiplicity, the steps are distributed over several kernels of at most $100$ dressing steps each, to limit the size and compile time of the generated kernels.

The second set of kernels, \texttt{t\_sum\_kernel}, assembles the per-topology numerators \eqref{eq:Vtopo}. For each closed loop it builds the colour-interference factor $\Ucal_0(I_N,h)$ of \eqref{eq:U0} from the colour components $\Acal_0^{(i)}(h)$ of the Born amplitude, the colour-interference matrix $\Kcal_{ij}$, and the colour coefficients $a_j(I_N)$, which completes step (b) of \cref{sec:theory:blocks}. In addition, the generated code applies at this stage two kinds of factors that are part of the diagram amplitude $\Acal_1(I_N,h)$ in \cref{sec:theory} but are not included in the segments and subtrees. These are a constant diagram prefactor $c(I_N)$, which collects couplings, symmetry factors and normalisations, and the propagator factors $1/k_a^2$ inside the subtrees attached to the loop, which, unlike in \eqref{eq:treerec}, are factored out of the tree recursion. The weighted closed loop is then added to the coefficients $\Vcal_{\mu_1\ldots\mu_r}(t)$ of the topology $t$ with $I_N\in\Omega_N(t)$, stored in $T^{\mathrm{sum}}_N$. Since $T^{\mathrm{sum}}_N$ is not reset between helicity iterations, it accumulates the sum over $h$ in \eqref{eq:Vtopo}.

After the helicity loop, $T^{\mathrm{sum}}_N$ contains the complete output of the numerator phase, \ie the interface to the reduction phase identified in \cref{sec:theory:interference}. It is the only quantity copied from the device to the host, where it is contracted with the tensor integrals according to \eqref{eq:W01tensor}, \ie step (e) of \cref{sec:theory:blocks}. In this paper the tensor integrals are replaced by the fake tensor integrals \eqref{eq:fakeTI}, so that the contraction yields \eqref{eq:W01fake}. The counterterms of step (f) in \cref{sec:theory:blocks} are not included in the ported code, as they are tree-level expressions that are cheap to evaluate and are not needed as inputs to steps (a)--(d).

Being a direct port, the native implementation inherits, apart from the event index, the memory layout of the Fortran\,90 code and its decomposition into many small operations, each of which reads its inputs from and writes its result to memory. Both were designed for sequential execution on a single CPU core. In particular, every open loop of the process keeps its own slot throughout a helicity iteration, the closed loops are stored as an intermediate result before being added to $T^{\mathrm{sum}}_N$, and every dressing step reads its input from and writes its output to device memory. These properties are the starting point for the optimisations described in \cref{sec:accelerated}.
\subsection{Validation}
\label{sec:native:validation}
We assess the native port in two complementary ways. First, we compare it with \OpenLoops in double precision over a large sample of phase-space points, covering nine processes and four GPUs (\cref{sec:native:validation:processes}). This tests whether the translation and parallel execution preserve the numerical results across processes and hardware. Second, we compare both implementations with a quadruple-precision \OpenLoops reference along sequences approaching soft and collinear limits (\cref{sec:native:validation:sc_regions}). This tests whether the port introduces additional loss of accuracy in difficult kinematic regions. All \PepperOLshort evaluations use double precision, without a precision-rescue mechanism.

In both tests, we contract the numerator coefficients with the fake tensor integrals of \eqref{eq:fakeTI}. The quantity we compare is the real, normalised sum over topologies,
\begin{equation}
  \label{eq:W01tilde}
  \widetilde{\Wcal}_{01}
  = \frac{1}{N_\mathrm{hcs}}\sum_{t} \mathrm{Re}\,\widetilde{\Wcal}_{01}(t),
\end{equation}
where $\widetilde{\Wcal}_{01}(t)$ is defined in \eqref{eq:W01fake}. The same fake tensor integrals are used in both codes, so the comparison is independent of numerical tensor-integral reduction. Agreement in this test is evidence for the correctness of the ported $\Mcal_{1,4\mathrm{D}}$ numerator calculation; it does not validate a complete physical one-loop matrix element, which also requires physical tensor integrals. The same fake tensor integrals are used for the timings in \cref{sec:performance}. The contraction then has the same tensor structure and arithmetic operation count as in a physical calculation, but the timings do not include the evaluation of physical tensor integrals or numerical rescue in the reduction library.
\subsubsection{Agreement across processes and hardware}
\label{sec:native:validation:processes}
We consider nine processes: two-, three- and four-jet production in each of the $gg$, $d\bar d$ and $dd$ initial states, \ie $gg\to gg,\,ggg,\,gggg$, $d\bar d\to gg,\,ggg,\,gggg$ and $dd\to dd,\,ddg,\,ddgg$. The phase-space points are generated with a pre-release version of \Sherpa ~3.1.0~\cite{Sherpa:2024mfk}, using the phase-space generator of \Comix~\cite{Gleisberg:2008fv}. We generate weighted Born-level events for $pp$ collisions at $\sqrt{s}=13.6\,\mathrm{TeV}$, using the NNPDF3.0 NLO PDF set (\texttt{NNPDF30\_nlo\_as\_0118})~\cite{NNPDF:2014otw}, interfaced via \LHAPDF~\cite{Buckley:2014ana}, and the dynamical scale $\mu^2=H_T^2$.

\begin{figure}[h!]
    \centering
    \includegraphics[width=\textwidth]{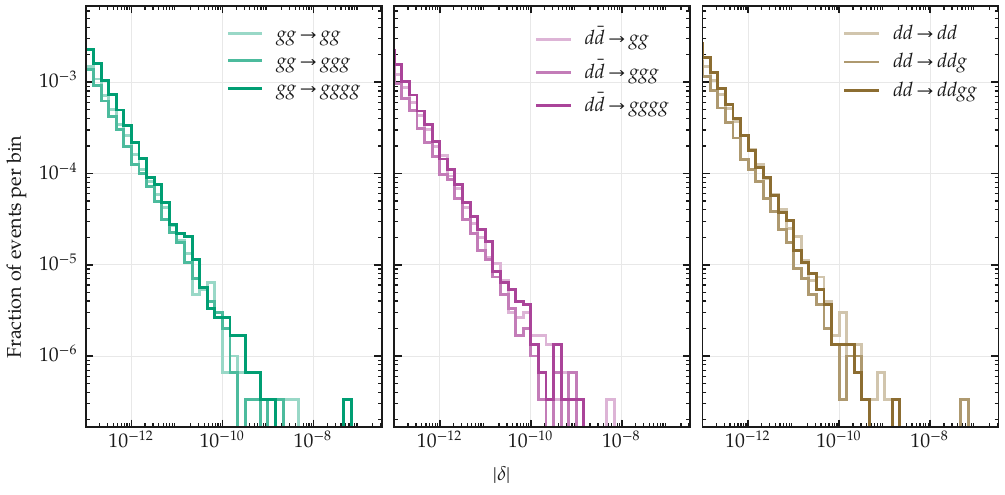}
    \caption{Tails of the distribution of $|\delta|$, \eqref{eq:delta}, between the native \PepperOLshort implementation and \OpenLoops, for $3\times10^6$ points per process on an NVIDIA H100 NVL. Each panel shows one process family. The histograms give the fraction of all points of a process per logarithmic bin, with six bins per decade; bit-identical points, for which $\delta = 0$, lie outside the logarithmic axis.}
    \label{fig:validation:tails}
\end{figure}

\begin{figure}[h!]
    \centering
    \includegraphics[width=\textwidth]{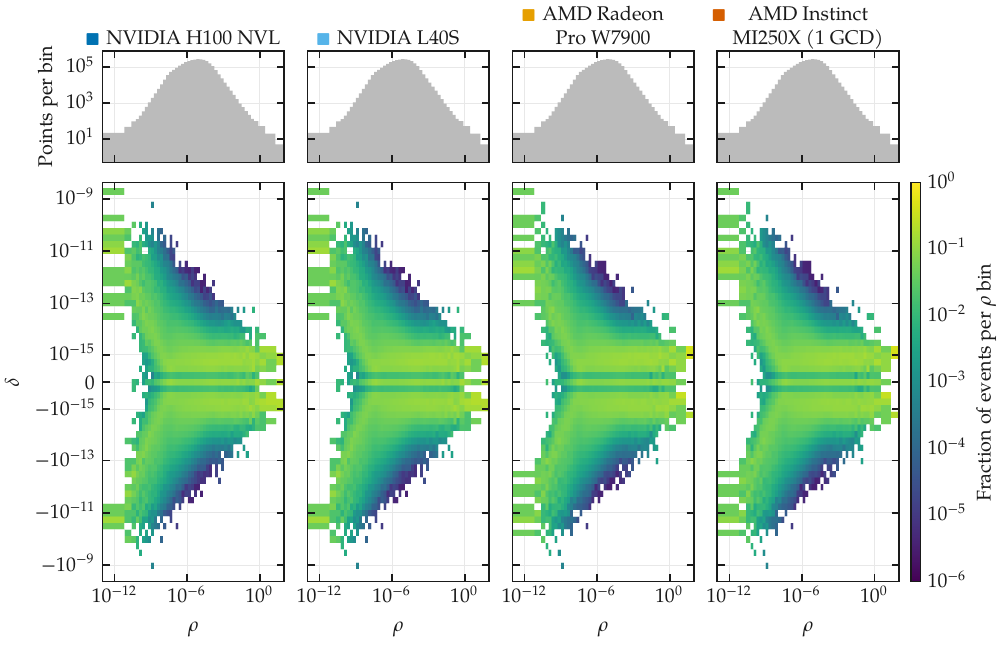}
    \caption{Signed relative difference $\delta$ in \eqref{eq:delta} between the native \PepperOLshort implementation and \OpenLoops for $gg\to ggg$ as a function of the Born-normalised reference magnitude $\rho$ in \eqref{eq:rho-ratio-to-born}. The four panels correspond to the NVIDIA H100 NVL, NVIDIA L40S, AMD Radeon PRO W7900 and AMD Instinct MI250X, using the same $3\times10^6$ phase-space points. The upper panels show the number of points per $\rho$ bin. Each column in the lower panels is normalised to the number of points in that bin, so that the colour gives the conditional fraction of points with a given $\delta$, on a common logarithmic colour scale. The vertical axis is logarithmic in $|\delta|$ and linear for $|\delta| < 10^{-16}$; the central strip includes the points that agree exactly with \OpenLoops.
    }
    \label{fig:validation:values}
\end{figure}

We require $n$ jets, where $n$ is the number of final-state partons of the process. Jets are clustered with the anti-$k_t$ algorithm~\cite{Cacciari:2008gp} with $R=0.4$ and must satisfy $p_T>20\,\mathrm{GeV}$; no rapidity cut is applied. The same settings are used for all processes, and for each process we generate $3\times10^6$ points in double precision. These points are supplied unchanged to \OpenLoops (``\OL'') and \PepperOLshort. For each point, we define the signed relative difference
\begin{equation}
    \delta = \frac{\widetilde{\Wcal}_{01}^{\PepperOLshort}-\widetilde{\Wcal}_{01}^{\OL}}
                  {\widetilde{\Wcal}_{01}^{\OL}}\,.
                  \label{eq:delta}
\end{equation}
We first compare all nine processes on an NVIDIA H100 NVL GPU. \Cref{fig:validation:tails} shows the tails of the distribution of $|\delta|$, grouped by process family. The fraction of points that reproduce \OpenLoops bit for bit ranges from 5.28\% for $gg\to gggg$ to 18.55\% for $d\bar d\to gg$. Within each family, this fraction decreases with the multiplicity, consistent with the increasing number of floating-point operations that can round differently in the two implementations.
The median of $|\delta|$ ranges from $3.2\times10^{-16}$ for $d\bar d\to gg$ to $1.1\times10^{-15}$ for $gg\to gggg$, and only two of the $27\times10^{6}$ points have $|\delta|>10^{-8}$. To interpret these rare larger differences, it is useful to compare the size of the reference value with the Born contribution.
We therefore introduce
\begin{equation}
    \rho = \frac{|\widetilde{\Wcal}_{01}^{\OL}|}{|\Wcal_{00}^{\OL}|},
     \label{eq:rho-ratio-to-born}
\end{equation}
with $\Wcal_{00}^{\OL}$ defined in \cref{sec:theory:densities}. For $gg\to ggg$, \cref{fig:validation:values} shows the signed relative difference $\delta$ as a function of $\rho$ on four GPUs: the NVIDIA H100 NVL, NVIDIA L40S, AMD Radeon PRO W7900 and AMD Instinct MI250X. All four evaluations use the same $3\times10^{6}$ phase-space points and the same CPU reference.

The largest relative differences are concentrated at small $\rho$, where the reference quantity is small compared with the Born contribution. In this region, a small absolute difference can become a very large relative difference because the denominator of \eqref{eq:delta} is small. This pattern is consistent with rounding errors being amplified by cancellations in the summed interference. It does not, by itself, identify soft or collinear configurations, nor does it imply a small physical differential cross section: $\widetilde{\Wcal}_{01}$ is an auxiliary quantity built from fake tensor integrals. The dedicated limit study below addresses numerical stability near soft and collinear configurations directly.

The signed differences are approximately symmetric about zero. The results are bit-identical between the two NVIDIA GPUs and, separately, between the two AMD GPUs. The largest absolute relative differences for $gg\to ggg$ are $2.1\times10^{-9}$ on NVIDIA and $1.5\times10^{-9}$ on AMD. Taken together, the process and hardware comparisons show agreement consistent with double-precision rounding over the tested sample, including the rare points with enhanced relative differences.
\subsubsection{Stability in soft and collinear limits}
\label{sec:native:validation:sc_regions}
Agreement between the two double-precision implementations does not establish their accuracy relative to a higher-precision reference. We therefore construct sequences of phase-space points approaching a single soft or collinear limit and compare both implementations with \OpenLoops in quadruple precision. The sequences start from $10^3$ random points generated with RAMBO~\cite{Kleiss:1985gy} at $\sqrt{s}=100\,\mathrm{GeV}$. The momentum of parton $b$ is varied so that it becomes soft or collinear to parton $a$, while recoil restores momentum conservation and the on-shell conditions. The approach is controlled by a scaling parameter $\lambda = 10^{-n/2}$, $n = 0, \ldots, 20$, with $\theta_{ab}\propto\lambda$ in the collinear and $E_b\propto\lambda$ in the soft sequences. The parametrisation is based on Ref.~\cite{Czakon:2010td}, and we follow the scaling procedure of Ref.~\cite{Bothmann:2024hgq}, which studied the numerical stability of tree-level matrix elements. We restrict it to the single soft and final-state collinear limits, and the recoil is absorbed by the two other final-state partons, one of which keeps its direction. We evaluate the sequences with \OpenLoops in quadruple precision (qp) to obtain a reference, and evaluate the same momenta, rounded to double precision (dp), with \PepperOLshort and \OpenLoops. For either double-precision implementation $X$, the comparison uses
\begin{equation}
    \Delta_X = \frac{|\widetilde{\Wcal}_{01}^{X,\mathrm{dp}}-\widetilde{\Wcal}_{01}^{\OL,\mathrm{qp}}|}
                  {|\widetilde{\Wcal}_{01}^{\OL,\mathrm{qp}}|}.
                  \label{eq:qp-delta}
\end{equation}
\begin{figure}[htbp!]
  \centering
  \includegraphics[width=\textwidth]{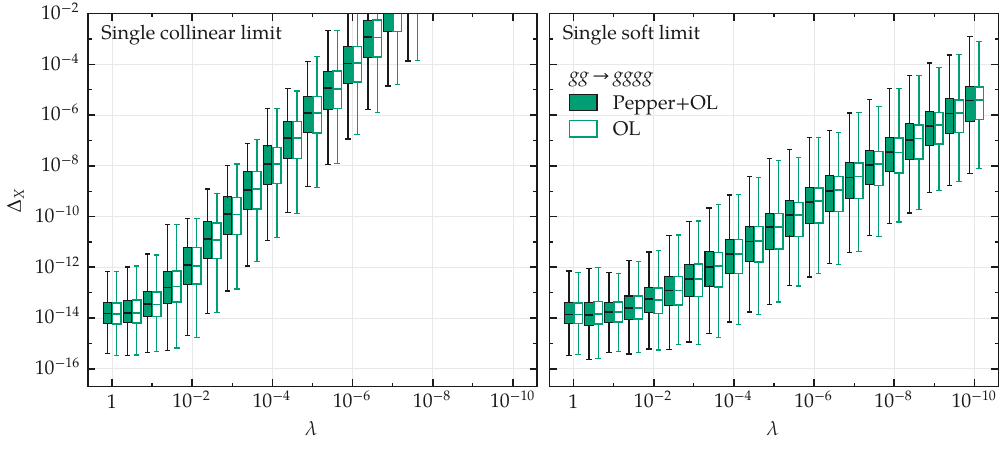}
  \caption{Relative deviation $\Delta_X$, \eqref{eq:qp-delta}, of the double-precision $gg\to gggg$ results of the native \PepperOLshort implementation (filled boxes, NVIDIA H100 NVL) and of \OpenLoops (open boxes) from the quadruple-precision \OpenLoops reference, as a function of the scaling parameter $\lambda$, along the single collinear (left) and single soft (right) sequences. Each box extends from the 25th to the 75th percentile of the sample at a given $\lambda$ (1000 points before exclusion). The line marks the median and the whiskers extend to the most extreme points within 1.5 interquartile ranges of the respective quartiles (in $\log_{10}\Delta_X$); points beyond the whiskers are not drawn. In the collinear limit, $\Delta_X$ saturates at $\mathcal{O}(1)$ for $\lambda\lesssim10^{-8}$, so no correct digits remain. In this region, \OpenLoops returns NaN for up to 24\% of the points, which are omitted.}
  \label{fig:validation:ir}
\end{figure}
\Cref{fig:validation:ir} shows that the deviations grow approximately as $\lambda^{-2}$ in the collinear limit and $\lambda^{-1}$ in the soft limit, over the range in which these trends can be resolved. These powers correspond to the inverse scaling of the small invariants, $s_{ab}\propto\theta_{ab}^2\propto\lambda^2$ and $s_{bj}\propto E_b\propto\lambda$, with $j$ any other parton. This follows from a simple estimate: an absolute error of order $\epsilon_{\mathrm{dp}}\,s$ in a small invariant $s_{ab}$ gives a relative error of order $\epsilon_{\mathrm{dp}}\,s/s_{ab}$, where $s$ is the hard scale and $\epsilon_{\mathrm{dp}} \sim 10^{-16}$ characterises double-precision rounding. The observed scaling is therefore consistent with sensitivity to rounded input momenta and to cancellations in evaluating small invariants; it does not distinguish these effects by itself. In the collinear sequence, $s_{ab}/s$ falls below $\epsilon_{\mathrm{dp}}$ for $\lambda\lesssim10^{-8}$, so the small invariant can no longer be resolved in double precision and both implementations saturate at $\Delta_X\sim1$. The two double-precision implementations show comparable deviations from the quadruple-precision reference throughout the tested sequences, including the onset of this saturation. Thus, the native port shows no evidence of additional numerical instability relative to \OpenLoops in these limits. 
\section{Memory-efficient accelerated implementation}
\label{sec:accelerated}
\subsection{Algorithm}
\label{sec:accelerated:algorithm}
The native implementation of \cref{sec:native:algorithm} reproduces the \OpenLoops Fortran\,90 code operation by operation, which makes it an ideal reference, but it is not adapted to GPU hardware. As discussed in \cref{sec:native:algorithm}, it inherits from the Fortran\,90 code a memory layout and a decomposition into many small operations that were designed for sequential execution on a single CPU core:
\begin{enumerate}[label=(\roman*),noitemsep]
  \item all open loops are stored with the shape of a gluon line, and every open loop keeps its own slot in the open-loop arrays throughout a helicity iteration, whether or not it is still needed;
  \item closed loops are written to the closed-loop arrays by \texttt{g\_tensor\_kernel}, only to be read back by \texttt{t\_sum\_kernel};
  \item every dressing step reads its input from and writes its output to device memory, and each thread executes long sequences of different dressing steps one after another.
\end{enumerate}
On a GPU, these properties are costly. A dressing step performs only a few arithmetic operations per tensor coefficient that it reads and writes, so that the numerator recursion is expected to be limited by memory traffic rather than by arithmetic throughput. In addition, a kernel that executes long sequences of different dressing steps requires many registers, the fast storage local to each GPU core. If they are exhausted, data is spilled to slower memory, and fewer threads can run concurrently on the GPU, \ie its occupancy drops. Moreover, the device memory required per event limits the number of events that can reside on the device at the same time, and thus the batch size available to keep the GPU busy.

The implementation described in this section, which we refer to as the improved implementation, addresses these limitations while leaving the mathematical content of the recursion untouched. It performs the same dressing and loop-closing operations, with the same parent--child reuse of open loops, and produces the same coefficients $\Vcal_{\mu_1\ldots\mu_r}(t)$ in $T^{\mathrm{sum}}_N$. Only the storage of the tensors, the grouping of operations into kernels, and their order are changed, so that the results differ from those of the native implementation only by floating-point rounding (\cref{sec:accelerated:validation}). All changes rely on the property, emphasised in \cref{sec:theory:reduction}, that the sequence of operations and the memory layout of the numerator recursion are known at process-generation time and identical for every phase-space point. They can therefore be planned entirely by the code generator \texttt{pepper-codegen}, much like a compiler plans the use of registers and memory for a fixed program, and they are applied automatically to every process. Three goals guide them: reducing the device memory per event, reducing register spilling and increasing occupancy, and reducing the memory traffic and the overhead of individual operations.

We describe the optimisations in three steps: the storage of individual tensors (\cref{sec:accelerated:storage}), the organisation of the operations into kernels (\cref{sec:accelerated:kernels}), and the allocation of device memory based on the resulting schedule (\cref{sec:accelerated:pool}). For illustration, we quote numbers for $gg\to gg$ unless stated otherwise. The benefit of the optimisations grows with the multiplicity of the process, since the numerator recursion then accounts for a larger fraction of the total run time (\cref{sec:performance}).
\subsubsection{Tensor storage}
\label{sec:accelerated:storage}

Two aspects of the tensor storage are changed: the shape of the individual tensors and the placement of the event index. In the native implementation, every open loop is stored with the shape $4\times N_{\mathrm{tcoeff}}(R)\times4$ of a gluon line, where the two indices of dimension four carry the open indices $\beta_0$ and $\beta_k$. For other types of loop lines, many of these components vanish identically. Along a scalar/ghost line both open indices are trivial, and the shape reduces to $1\times N_{\mathrm{tcoeff}}(R)\times1$. Along a massless quark line, the chiral block structure of the vertices and propagators determines which components can be non-zero. For each value of the cut index $\beta_0$, only two components of the dressed Dirac index need to be stored. Their positions are known at generation time and specified by a chirality argument, reducing the shape to $4\times N_{\mathrm{tcoeff}}(R)\times2$. The improved implementation realises the three shapes as template arguments of a common tensor type, \texttt{Lane\_tensor}, so that the size of every tensor is known to the compiler. This reduces the storage per open loop by a factor of two for quark lines and by a factor of sixteen for scalar/ghost lines.

The second aspect of tensor storage is the placement of the event index. On the GPU backend of the native implementation, the event index is the fastest-running index of every array. Neighbouring threads, which process neighbouring events, therefore access neighbouring memory addresses when they read the same tensor component, so that their accesses are coalesced into few memory transactions. However, consecutive components of the tensor of a single event are separated by the full batch size in memory. A thread working through a tensor thus touches addresses that are spread over a range proportional to the batch size, which results in a very sparse memory access pattern that makes poor use of the GPU caches and address translation hardware. The improved implementation therefore splits the index of event \texttt{evt} into a lane index $\texttt{lane}=\texttt{evt}\bmod 32$ and a block index $\texttt{block}=\lfloor\texttt{evt}/32\rfloor$, and stores each value at position $(\texttt{lane},\ldots,\texttt{block})$, with the tensor indices in between, $\texttt{lane}$ the fastest- and $\texttt{block}$ the slowest-running index. For every tensor component, the 32 events of one block are adjacent in memory, so that 32 neighbouring threads that read the same component still read 32 neighbouring numbers. At the same time, all components belonging to one block are stored contiguously. This is an array-of-structures-of-arrays (AoSoA) layout. The block length of 32 matches the warp size of NVIDIA GPUs and is a compile-time parameter. Since a block of 32 complex doubles already spans 512 bytes, the same choice also yields coalesced accesses on AMD GPUs, whose wavefronts comprise 64 threads on the MI250X and, by default, 32 on the W7900. The blocked arrays are declared with an explicit \texttt{LayoutLeft} in \Kokkos, so that \texttt{lane} is the fastest-running index on all backends.
\subsubsection{Kernels and scheduling}
\label{sec:accelerated:kernels}
The first optimisation of the kernels concerns dressing operations that do not involve the loop momentum $q$ and therefore do not raise the rank. Such a step acts only on the open index $\beta_k$: for each tensor coefficient and each value of $\beta_0$, the corresponding column of its output depends only on the same column of its input. Its output therefore does not need to be stored. Instead, the improved implementation wraps the input of such a step in a lightweight object that computes a column of the output only when the consuming step reads it, for instance a triple-gluon vertex or a quark propagator, which raises the rank. The fused step performs more arithmetic, but saves one complete write and read of an intermediate open loop in device memory. For $gg\to gg$ this reduces the number of individual dressing steps from 356 to 258.

The same idea removes the closed-loop arrays. In the native implementation, each loop-closing step writes a closed loop into the closed-loop array, from which \texttt{t\_sum\_kernel} later reads it, multiplies it with its weight, and adds it to $T^{\mathrm{sum}}_N$. This weight consists of the colour-interference factor $\Ucal_0(I_N,h)$, the diagram prefactor $c(I_N)$ and the subtree denominators, all of which are available before the recursion starts. The improved implementation therefore merges \texttt{g\_tensor\_kernel} and \texttt{t\_sum\_kernel}: each loop-closing step directly adds its weighted closed loop to $T^{\mathrm{sum}}_N$.

After these fusions, every remaining step is either an open step, which reads an open loop and writes a new one, or a closing step, which reads an open loop and adds its contribution to $T^{\mathrm{sum}}_N$. In the native implementation, each thread executes these steps one after another in kernels of up to 100 steps. However, many of the steps are mutually independent, for instance the steps that dress different open loops, or the steps that attach different segments to the same parent open loop. Independent open steps that apply the same type of vertex to input open loops of the same rank perform identical operations on different data. They are therefore collected into a group that is executed as a single kernel, whose parallelisation index runs over both the steps in the group and the events. The steps within a group differ only in the positions from which they read and to which they write. Closing steps of the same type are grouped in the same way, with one complication. Closing steps of diagrams that belong to the same topology add to the same entries of $T^{\mathrm{sum}}_N$, and executing them in parallel would require atomic additions. Within a group, steps that write to the same entry are therefore executed one after another by the same thread, while steps that write to different entries are executed in parallel, so that no atomic operations are needed. For the simple $gg\to gg$ example, the 258 steps are executed in 102 such groups, each of which is a single device kernel. In contrast to the native implementation, every kernel thus implements a single type of operation, and it exposes the parallelism between independent steps in addition to that between events.

The grouping of steps and the order of the groups are determined at generation time by a scheduler in \texttt{pepper-codegen}. A step is ready once the open loop that it reads has been computed; initially, these are all steps that read $\Ncal_0$. The scheduler repeatedly forms the next group from ready steps of a single type, choosing among the types according to the following criteria, in decreasing order of precedence:
\begin{enumerate}[noitemsep]
  \item the highest input rank,
  \item closing steps before open steps,
  \item the type with the most ready steps.
\end{enumerate}
The first two criteria advance each open loop towards its closure as quickly as possible, so that open loops are consumed soon after they have been produced and their storage can be reused (\cref{sec:accelerated:pool}). The third criterion maximises the parallelism within a group. The maximum number of steps per group balances these two aspects, since larger groups expose more parallelism but can keep more open loops alive at the same time. It is currently chosen empirically as 4, 16 and 64 for $2\to2$, $2\to3$ and $2\to4$ processes, respectively.
\subsubsection{Memory pool}
\label{sec:accelerated:pool}
In the native implementation, every open loop occupies its own slot for a whole helicity iteration, so that the open-loop memory per event, $16\sum_R N_{\mathrm{tcoeff}}(R)\,n_{\mathrm{slot}}(R)$ complex numbers, grows with the total number of open loops in the process. However, an open loop is needed only between the step that writes it and the last step that reads it, and the scheduler of \cref{sec:accelerated:kernels} is designed to keep this interval short. Since the schedule is fixed at generation time, \texttt{pepper-codegen} determines for every open loop the group that writes it and the last group that reads it. It then assigns each open loop an offset in a single array per event, the pool, which is shared by the open loops of all ranks and all types of loop lines. The assignment proceeds through the open loops in the order in which they are written. Before an open loop is placed, all open loops whose last reader ran in an earlier group are released, and adjacent free ranges are merged. The open loop is then placed in the smallest free range that is large enough, or appended at the end of the pool, which then grows. Only the initial open loop $\Ncal_0$ ($4\times1\times4$) and its chiral counterpart for quark lines ($4\times1\times2$) are never released. The pool size is therefore governed by the storage needed for simultaneously live open loops, together with any fragmentation introduced by the allocation scheme, rather than by the sum of all intermediate tensor sizes. \Cref{tab:loopmemory} illustrates the effect for $gg\to gg$, $gg\to ggg$ and $gg\to gggg$, where, combined with the adapted tensor shapes, the open-loop memory per event shrinks by factors of about 15, 23 and 7, respectively. The smaller footprint leaves room for larger event batches, subject to the memory required by the other data structures.
\begin{table}[hb!]
    \centering
    \caption{Open-loop memory per event, in complex doubles (16\,B each) in $gg\to gg$, $gg\to ggg$ and $gg\to gggg$. In the native implementation, the open loops of each rank $R$ are stored in an array of shape $4\times N_{\mathrm{tcoeff}}(R)\times4\times n_{\mathrm{slot}}(R)$ (\cref{sec:native:algorithm}). In the improved implementation, all open loops share a single memory pool (\cref{sec:accelerated:pool}).}
    \label{tab:loopmemory}
    \small
    \setlength{\tabcolsep}{2pt}
    \setlength{\aboverulesep}{0pt}
    \setlength{\belowrulesep}{0pt}
    \renewcommand{\arraystretch}{1.25}
    \makebox[\textwidth][c]{%
    \begin{tabular}{|@{\hspace{0.8em}}cr | rr@{\hspace{0.8em}}|rr@{\hspace{0.8em}}|rr@{\hspace{0.8em}}|}
        \toprule
        $R$ & $N_{\mathrm{tcoeff}}$ & $n_{\mathrm{slot}}$ ($gg\to gg$) & Size & $n_{\mathrm{slot}}$ ($gg\to ggg$) & Size & $n_{\mathrm{slot}}$ ($gg\to gggg$) & Size \\
        \midrule[0.08em]
        0 &   1 &  54 &     864 & 220 &   3\,520 & 401 &   6\,416 \\
        1 &   5 &  66 &  5\,280 & 190 &  15\,200 & 506 &  40\,480 \\
        2 &  15 &  63 & 15\,120 & 384 &  92\,160 & 618 & 148\,320 \\
        3 &  35 &  21 & 11\,760 & 209 & 117\,040 & 328 & 183\,680 \\
        4 &  70 & --- &     --- &  74 &  82\,880 & 180 & 201\,600 \\
        5 & 126 & --- &     --- & --- &      --- &  72 & 145\,152 \\
        \midrule
        \multicolumn{2}{|@{\hspace{1.8em}}l}{Native total}   & \multicolumn{2}{|@{\hspace{0.8em}}r|}{33\,024 (528\,kB)} & \multicolumn{2}{|@{\hspace{0.8em}}r|}{310\,800 (4.97\,MB)}  & \multicolumn{2}{|@{\hspace{0.8em}}r|}{725\,648 (11.6\,MB)} \\
        \multicolumn{2}{|@{\hspace{1.8em}}l}{Shared total} &  \multicolumn{2}{|@{\hspace{0.8em}}r|}{2\,184 (35\,kB)}  &   \multicolumn{2}{|@{\hspace{0.8em}}r|}{13\,544 (217\,kB)}  & \multicolumn{2}{|@{\hspace{0.8em}}r|}{105\,496 (1.69\,MB)} \\
        \midrule[0.08em]
        \multicolumn{3}{|@{\hspace{0.8em}}l}{\textbf{Reduction}}      & $\mathbf{15.1\times}$ & & $\mathbf{22.9\times}$ & & $\mathbf{6.9\times}$ \\
        \bottomrule
    \end{tabular}}
\end{table}

\subsection{Validation}
\label{sec:accelerated:validation}
\subsubsection{Agreement across processes}
\begin{figure}[tbp!]
    \centering
    \includegraphics[width=1\linewidth]{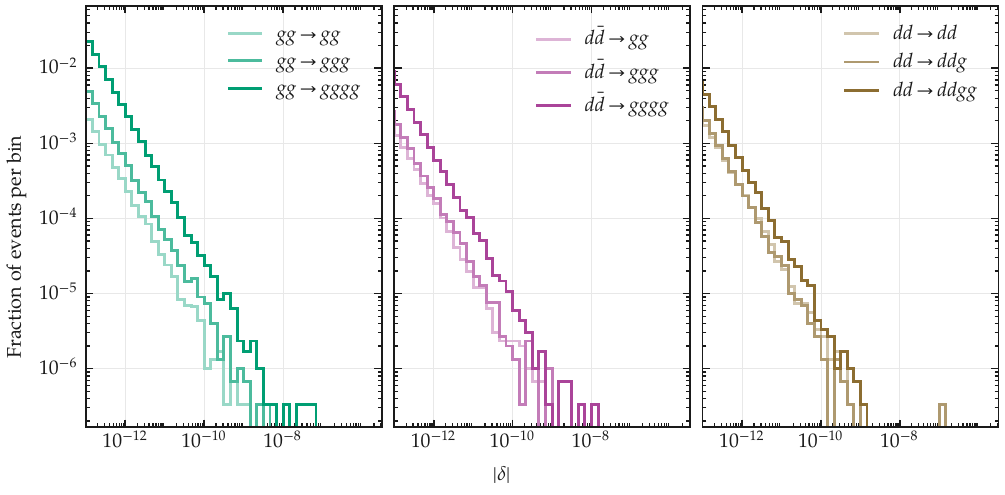}
    \caption{Tails of the distribution of $|\delta|$, \eqref{eq:delta}, between the improved \PepperOLshort implementation and \OpenLoops, for $3\times10^6$ points per process on an NVIDIA H100 NVL. Each panel shows one process family. The histograms give the fraction of all points of a process per logarithmic bin, with six bins per decade; bit-identical points, for which $\delta = 0$, lie outside the logarithmic axis.
    }
    \label{fig:optimised:tail}
\end{figure}

We repeat the comparison of \cref{sec:native:validation:processes} for the improved implementation. The results are shown in \cref{fig:optimised:tail}.
We use the same double-precision \OpenLoops reference values for $\widetilde{\Wcal}_{01}$ as used in \cref{sec:native:validation:processes}. Relative to the native implementation, the improved one loses between $0.04$ and $1$ decimal digit of agreement with the double-precision reference, as measured by $\log_{10}$ of the median of $|\delta|$, from $d\bar d\to gg$, where the two are almost indistinguishable, to $gg\to gggg$, where the median increases from $1.1\times10^{-15}$ to $9.8\times10^{-15}$. The shift affects both the bulk and the tails of the distributions, while the largest deviations remain of the same order in the two implementations.

This comparison measures agreement with a double-precision reference, rather than the absolute accuracy of either implementation. The fraction of points that reproduce \OpenLoops bit for bit drops from 5.28--18.55\% for the native implementation to 0.65--16.29\% for the improved one, again lowest for $gg\to gggg$ and highest for $d\bar d\to gg$. We attribute the difference to the changed order of floating-point operations: floating-point addition is not associative, and multiplication does not distribute exactly over addition. One example is the construction of the entries of $T^{\mathrm{sum}}_N$. A closed-loop tensor contributes through several colour structures, each with its own weighting coefficient. In the native algorithm, the closed loop is multiplied by each weighting coefficient separately (\cref{sec:native:algorithm}) and added to the corresponding entries of $T^{\mathrm{sum}}_N$ each time. In the improved implementation, the grouping is fixed at code generation: all weighting coefficients of a closed loop are first summed, and the sum is multiplied with the closed loop, which is then added to $T^{\mathrm{sum}}_N$ only once. Consistent with this, the loss in agreement grows with the number of external gluons, and thus with the number of colour structures per closed loop, from below $0.2$ digits for all $2\to2$ processes to about one digit for $gg\to gggg$. To assess accuracy, we next compare both implementations with \OpenLoops in quadruple precision.

\subsubsection{Stability in soft and collinear limits}
\label{sec:accelerated:sc}
\begin{figure}[tbp!]
    \centering
    \includegraphics[width=1\linewidth]{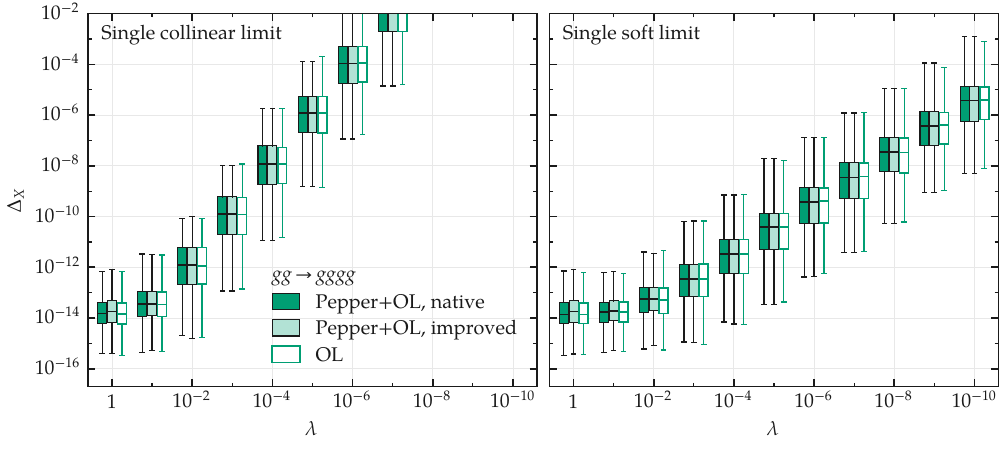}
    \caption{Relative deviation of the native and improved implementations  and of \OpenLoops in double precision from \OpenLoops in quadruple precision for $gg\to gggg$, along the single-collinear (left) and single-soft (right) sequences of \cref{sec:native:validation:sc_regions}. At each displayed value of $\lambda$ the three implementations are drawn side by side.
    }
    \label{fig:optimised:ir}
\end{figure}

We repeat the limit sequences of \cref{sec:native:validation:sc_regions} for $gg\to gggg$ with the improved implementation, using the same momenta and the same \OpenLoops quadruple-precision reference. \Cref{fig:optimised:ir} shows the deviation from this reference of the native and improved implementations and of \OpenLoops in double precision.

In both limits the three implementations lose precision at the same rate. As discussed in \cref{sec:native:validation:sc_regions}, this behaviour is consistent with the sensitivity to input rounding and cancellations when small invariants are evaluated. The comparisons show no evidence of an additional instability introduced by either implementation, but do not isolate the separate sources of numerical error.

At $\lambda=1$ the improved result is closer to the quadruple-precision reference than the native result for $44.5\,\%$ of the events and further away for $55\,\%$, while the two results agree bit for bit for the remaining $0.5\,\%$. The reordering thus mainly redistributes the rounding errors, with a bias towards larger ones. For comparison, the native result is closer to the quadruple-precision reference than double-precision \OpenLoops for about half of the events.

The direct comparison with the quadruple-precision reference also puts the result of \cref{fig:optimised:tail} into perspective. The median difference from double-precision \OpenLoops can increase by up to one order of magnitude after optimisation, even when the change in accuracy against the quadruple-precision reference is much smaller. For $gg\to gggg$, the median of $\Delta_X$ over the $2000$ starting points ($\lambda=1$) of the collinear and soft sequences increases from $1.44\times10^{-14}$ for the native implementation to $1.81\times10^{-14}$ for the improved implementation, a change of $0.10$ decimal digits. The corresponding median for \OpenLoops in double precision is $1.41\times10^{-14}$. This is because, already at $\lambda=1$, both double-precision results deviate from the quadruple-precision reference by about $10^{-14}$, which is at least of the same order as the difference between them in \cref{fig:optimised:tail}, so that the reordering changes their accuracy only marginally. The native and improved implementations therefore exhibit comparable stability to \OpenLoops in the tested soft and collinear sequences.

\section{Performance}
\label{sec:performance}
\subsection{Speed-ups}
\label{sec:performance:speedups}
We measure the throughput of the native and improved implementations (Nat.\ and Imp.) for the nine processes of \cref{sec:native:validation:processes}. The hardware and software environments are listed in \cref{tab:hardware}.
\begin{table}[htbp]
\centering
\footnotesize
\setlength{\tabcolsep}{5pt}
\makebox[\textwidth][c]{%
\begin{tabular}{l l l l l l l l}
\toprule
Code & Hardware & GCC & CMake & GPU Toolkit & Backend & Kokkos arch. & Flags \\
\midrule
\OpenLoops      & AMD EPYC 9655 (1 and 95 cores) & 11.3.0 & --     & --         & CPU  & --                    & \texttt{-O3}$^{\dagger}$ \\
\PepperOLshort  & AMD EPYC 9655 (1 core)    & 11.3.0 & 3.26.2 & --         & CPU  & --                    & \texttt{-O3} \\
\PepperOLshort  & NVIDIA H100 NVL           & 11.3.0 & 3.26.2 & CUDA 12.8  & CUDA & \texttt{HOPPER90}     & \texttt{-O3} \\
\PepperOLshort  & NVIDIA A100               & 11.4.0 & 4.2.0  & CUDA 12.2  & CUDA & \texttt{AMPERE80}     & \texttt{-O3} \\
\PepperOLshort  & NVIDIA L40S               & 11.3.0 & 3.26.2 & CUDA 12.8  & CUDA & \texttt{ADA89}        & \texttt{-O3} \\
\PepperOLshort  & AMD Instinct MI250X (1 GCD) & 14.2.0 & 3.28.3 & ROCm 6.3.4 & HIP  & \texttt{AMD\_GFX90A}  & \texttt{-O3} \\
\PepperOLshort  & AMD Radeon PRO W7900      & 11.3.0 & 3.26.2 & ROCm 7.2.4 & HIP  & \texttt{AMD\_GFX1100} & \texttt{-O3}$^{*}$ \\
\bottomrule
\end{tabular}}

\smallskip
\parbox{\textwidth}{\footnotesize $^{\dagger}$\OpenLoops is built with SCons~4.5.2.\\
$^{*}$For Nat., one of the loop-dressing source files only compiles with \texttt{-O2} on this card; all other files use \texttt{-O3}.}
\caption{Hardware and software configurations used for the timings.
}
\label{tab:hardware}
\end{table}

For \PepperOLshort we quote two timings per event. The \emph{end-to-end} time is the total time per event of the benchmark using fake tensor integrals, rather than the time for a complete physical one-loop calculation. It includes the numerator recursion on the device, the device-to-host transfer of $T^{\mathrm{sum}}_N$ and the fake tensor contraction on the host. The \emph{device-only} time is the end-to-end time minus the transfer and the host stages. \PepperOLshort on a single core of the EPYC~9655 serves as a second baseline. GPU measurements were run at the optimal batch size, determined separately for Nat.\ and Imp.\ for each process and GPU. Each GPU timing is the median of five repeats, over $10^3$--$10^6$ points per repeat, depending on the process and the GPU, and excludes the one-off initialisation. 
The end-to-end times of the individual repeats deviate from the median by at most 4\,\% on the H100, the L40S and the W7900 and by at most 9\,\% on the A100 and the MI250X.

The \OpenLoops reference uses the original open-loop algorithm with fake tensor integrals and runs on a single pinned CPU core. Device-only results are compared with the time for the \OpenLoops numerator recursion alone, and end-to-end results with the complete \OpenLoops evaluation including the fake-integral contraction. The \OpenLoops times are medians of five repeats over $10^2$--$10^5$ points per process, depending on the multiplicity; the timings of the repeats agree within a few per cent.

\subsubsection{Device-only performance}
\begin{figure}[tbp]
  \centering
  \includegraphics[width=0.9\linewidth]{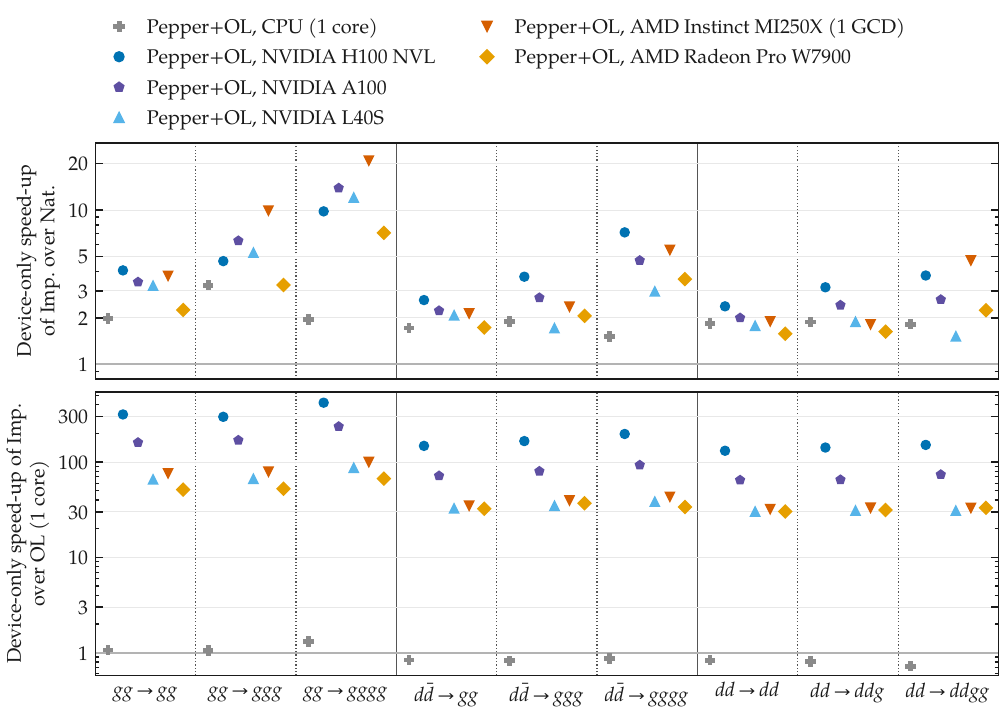}
  \caption{Device-only speed-up of Imp.\ over Nat.\ on the same hardware (top), and of Imp.\ over the \OpenLoops numerator recursion on a single CPU core (bottom). Device-only times exclude the device-to-host transfer and the host-side fake-tensor-integral stage; on the CPU, the same stages are excluded.}
  \label{fig:theoretical_speedup}
\end{figure}

\Cref{fig:theoretical_speedup} shows the device-only results, and \cref{tab:speedups} lists the values for the H100. On the H100, Imp.\ is 2.4--9.8 times faster than Nat.\ and 130--420 times faster than \OpenLoops. On the A100, the L40S, the MI250X and the W7900, it is 65--240, 30--90, 32--100 and 30--70 times faster than \OpenLoops on a single core, respectively. Across the five GPUs, the speed-up over \OpenLoops is larger for the purely gluonic processes than for those with external quarks, and largest for $gg\to gggg$, where it reaches 420 on the H100.

On a single CPU core, Imp.\ is 1.5--3.3 times faster than Nat.\ and 0.72--1.3 times as fast as \OpenLoops, so the GPU speed-ups come from the parallel evaluation of the phase-space points rather than from a faster sequential code. On the H100, the gain from Nat.\ to Imp.\ is 1.3--5.0 times larger than on the CPU.

\begin{table}[htbp]
  \centering
  \footnotesize
  \caption{Performance on the H100. $G$ denotes the speed-up of Imp.\ over Nat.: device-only on one CPU core and on the H100 ($G_{\mathrm{CPU}}$, $G_{\mathrm{dev}}$), and end-to-end on the H100 ($G_{\mathrm{e2e}}$). $S_{\mathrm{dev}}$ and $S_{\mathrm{e2e}}$ are the device-only and end-to-end speed-ups of Imp.\ over \OpenLoops on one CPU core, and $S_{\max}$ is the value $S_{\mathrm{e2e}}$ would reach if the device-only time vanished, with transfer and host times held fixed. $f_{\mathrm{Nat}}$ and $f_{\mathrm{Imp}}$ are the device-only shares of the end-to-end time.}
  \label{tab:speedups}
  \begin{tabular}{lrrrrrrrr}
    \toprule
    Process & $G_{\mathrm{CPU}}$ & $G_{\mathrm{dev}}$ & $G_{\mathrm{e2e}}$
      & $f_{\mathrm{Nat}}$ [\%] & $f_{\mathrm{Imp}}$ [\%]
      & $S_{\mathrm{dev}}$ & $S_{\mathrm{e2e}}$ & $S_{\max}$ \\
    \midrule
    $gg\to gg$         & 1.99 & 4.06 & 1.30 & 40.6 & 13.0 & 315 & 42.3 & 48.6 \\
    $gg\to ggg$        & 3.25 & 4.66 & 2.79 & 83.5 & 50.0 & 298 & 149  & 299  \\
    $gg\to gggg$       & 1.95 & 9.79 & 8.02 & 97.3 & 79.7 & 419 & 334  & 1650 \\
    \midrule
    $d\bar d\to gg$    & 1.72 & 2.61 & 1.03 & 9.5  & 3.8  & 148 & 6.59 & 6.85 \\
    $d\bar d\to ggg$   & 1.89 & 3.70 & 1.32 & 39.6 & 14.1 & 166 & 23.6 & 27.5 \\
    $d\bar d\to gggg$  & 1.52 & 7.16 & 3.58 & 81.0 & 40.5 & 197 & 79.9 & 134  \\
    \midrule
    $dd\to dd$         & 1.84 & 2.37 & 0.95 & 5.4  & 2.2  & 131 & 4.59 & 4.69 \\
    $dd\to ddg$        & 1.88 & 3.16 & 1.08 & 20.7 & 7.1  & 142 & 10.3 & 11.1 \\
    $dd\to ddgg$       & 1.82 & 3.76 & 1.69 & 52.5 & 23.5 & 151 & 35.7 & 46.7 \\
    \bottomrule
  \end{tabular}
\end{table}
\subsubsection{End-to-end performance}
\begin{figure}[htbp]
  \centering
  \includegraphics[width=\textwidth]{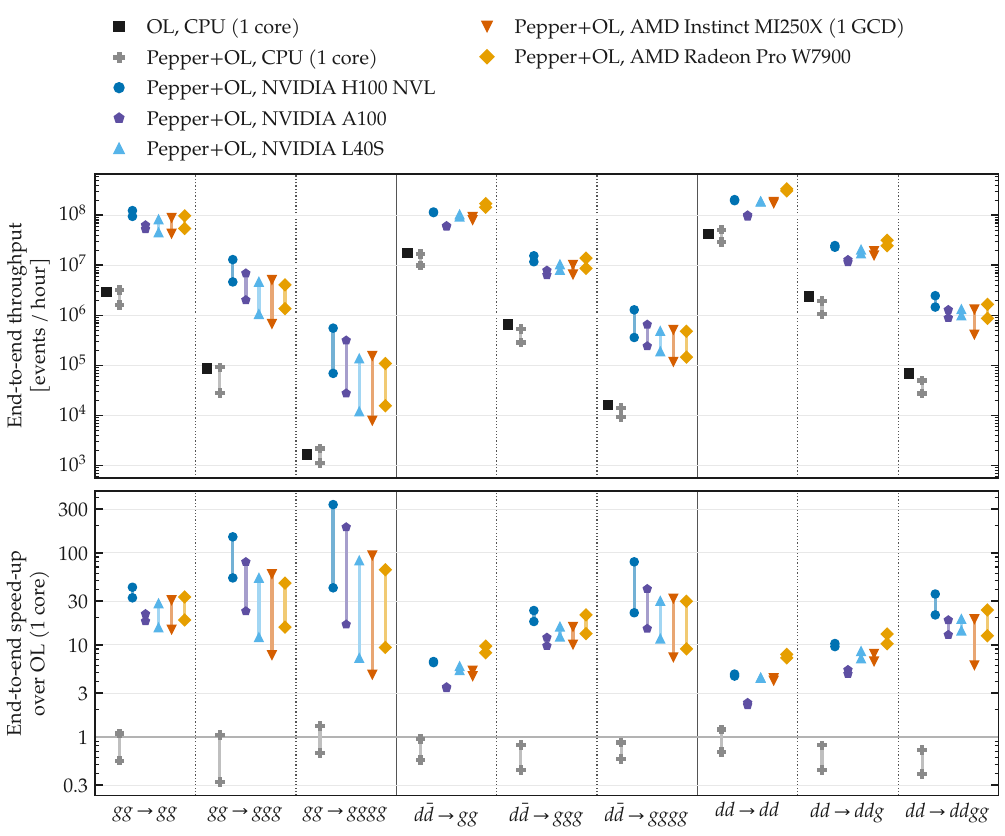}
  \caption{End-to-end throughput (top) and speed-up over single-core \OpenLoops (bottom), using fake tensor integrals. Each line connects Nat.\ (lower end) and Imp.\ (upper end) on the same device.}
  \label{fig:production}
\end{figure}
\Cref{fig:production} shows the end-to-end performance. Imp.\ is 4.6--330 times faster than \OpenLoops on the H100, and 2.2--190 times faster on the other GPUs. On the H100, the end-to-end gain from Nat.\ to Imp.\ is 0.95--8.0, compared with 2.4--9.8 for the device-only part.

On the H100, the end-to-end speed-up depends much more strongly on the multiplicity than the device-only one (\cref{tab:speedups}).
From $2\to2$ to $2\to4$ it rises by a factor of 8--12 in every family, from 4.6--42 to 36--330, whereas the device-only speed-up varies by less than a factor of 1.5 within a family.
This is because the device time grows faster with the multiplicity than the transfer and host time: the device share of the end-to-end time, $f_{\mathrm{Imp}}$, rises from 2--13\,\% for $2\to2$ to 24--80\,\% for $2\to4$.
For the $2\to2$ processes, the end-to-end speed-up therefore already lies within 13\,\% of its limit $S_{\max}$; for $dd\to dd$, even a vanishing device time would raise it only from 4.59 to 4.69.
For the $2\to4$ processes, in contrast, $S_{\max}$ exceeds the measured speed-up by a factor of 1.3--4.9, so that a faster numerator recursion would still translate into a faster end-to-end evaluation.
The purely gluonic processes become device-bound first: the device takes 50\,\% of the time already for $gg\to ggg$ and 80\,\% for $gg\to gggg$, compared with 24\,\% for $dd\to ddgg$.
For the memory-improved implementation, the transfer takes at most 5\,\% of the end-to-end time for any process and GPU.
With increasing multiplicity, the bottleneck therefore moves from the host-side  towards the numerator recursion on the device, while the transfer is not the limiting factor at any multiplicity.

The device-only speed-ups indicate what the current numerator implementation could approach if transfer and contraction became negligible. They do not predict the performance of a GPU contraction, whose cost would have to be added, or of a calculation with physical tensor integrals. 

The comparison so far is with a single CPU core, whereas a GPU replaces a multi-core CPU.
We therefore also run \OpenLoops as 95 independent single-threaded instances on the 95 available physical cores of one socket of the same CPU (AMD EPYC 9655), with the same settings.
Running on all cores at once slows each instance down, by a factor of 1.4 for $dd\to dd$ up to 3.6 for $dd\to ddgg$, so that the socket reaches only 26--68 times the single-core throughput.
Against this reference, Imp.\ on the H100 is 1.9--9.4 times faster for the numerator recursion alone.
End to end, the ratio spans two orders of magnitude, from 0.067 for $dd\to dd$ to 7.5 for $gg\to gggg$.
The GPU overtakes the socket at $2\to3$ for the purely gluonic processes (2.9) and only at $2\to4$ for the $d\bar d$ (2.8) and $dd$ (1.4) initial states.
On the other GPUs, the largest end-to-end gain over the socket is again reached for $gg\to gggg$, with 1.5--4.3.
The advantage of the GPU is therefore concentrated in the high-multiplicity processes that dominate the cost of NLO multijet calculations.

All GPUs used here support double precision in hardware, but with very different peak throughput. The L40S and the W7900 have a double-precision peak of about 1.43 and 0.96\,TFLOP/s, respectively\footnote{Neither NVIDIA nor AMD quotes an FP64 peak for these GPUs. Ada Lovelace GPUs execute 2 FP64 against 128 FP32 FMAs per SM and clock, so the FP32 peak of 91.6\,TFLOP/s of the L40S~\cite{nvidia:l40s} corresponds to $91.6/64 \approx 1.43$\,TFLOP/s. RDNA GPUs execute FP64 FMAs at 1/32 of the single-issue FP32 rate~\cite{amd:rocprof-rdna}, while the quoted FP32 peak of 61.3\,TFLOP/s of the W7900~\cite{amd:w7900} counts dual issue, giving $61.3/64 \approx 0.96$\,TFLOP/s.}. The peak double-precision throughput of the H100 is thus about 21 times that of the L40S, whereas its memory bandwidth is only about 4.5 times higher~\cite{nvidia:h100,nvidia:l40s}. For one GCD of the MI250X relative to the W7900, the ratios are about 25 and 1.9~\cite{amd:mi250x,amd:w7900}. The measured device-only throughput of Imp.\ differs by factors of 4.3--5.1 between the H100 and the L40S, and of 1.0--1.5 between the MI250X and the W7900. These ratios are far below those of the double-precision peaks (21 and 25), but close to or below those of the memory bandwidths (4.5 and 1.9), which is consistent with the expectation of \cref{sec:accelerated:algorithm} that the numerator recursion is limited by memory traffic rather than by arithmetic throughput.

\subsection{Node-level throughput and energy consumption}
\label{sec:performance:energy_consumption}
\begin{figure}[tb]
  \centering
  \begin{subfigure}{0.49\textwidth}
    \includegraphics[width=\textwidth]{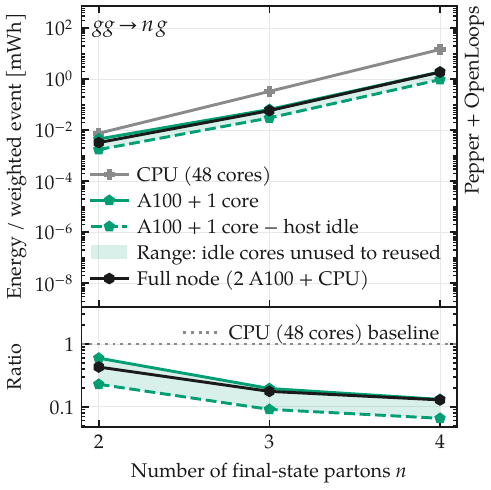}
    \caption{Energy per weighted event}
    \label{fig:energy:gg:energy}
  \end{subfigure}\hfill
  \begin{subfigure}{0.49\textwidth}
    \includegraphics[width=\textwidth]{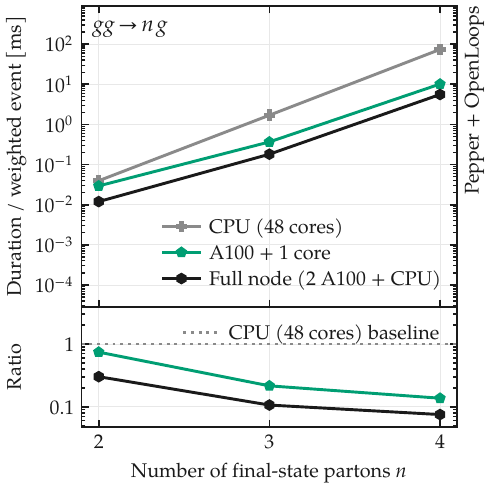}
    \caption{Duration per weighted event}
    \label{fig:energy:gg:duration}
  \end{subfigure}
  \caption{Energy (left) and duration (right) per weighted event of the end-to-end \PepperOLshort evaluation for $gg\to n\,g$ as a function of the number of final-state gluons $n$, measured on a node with two AMD EPYC 7443 CPUs (48 cores in total) and two NVIDIA A100 80GB GPUs. The energy is the integrated power draw of the whole system. The lower panels give the ratio to the CPU-only run on all 48 cores, for which the idle power of both GPUs is subtracted. For the run on one CPU core and one GPU, the idle power of the second GPU is subtracted (green). The dashed green curve in addition subtracts the idle power of the host, \ie it assumes that the remaining CPU cores are used for other work; the shaded band spans the range between these two extremes. For the full node, both GPUs run the \PepperOLshort job while the remaining 46 CPU cores run the CPU version of it, with each process pinned to its own physical core, and nothing is subtracted. Results for the other process families are shown in \cref{app:energy}.}
  \label{fig:energy:gg}
\end{figure}

The speed-ups of \cref{sec:performance:speedups} compare a single GPU with a single CPU core or socket. In production, the relevant question is rather how many events a complete compute node generates per unit of time and energy. We therefore measure the duration and energy per weighted event of the end-to-end \PepperOLshort evaluation, including the fake tensor contraction, on a dedicated server with two AMD EPYC 7443 CPUs (2$\times$24 physical cores, without simultaneous multithreading) and two NVIDIA A100 80GB PCIe GPUs. The CPU and GPU builds use the same improved implementation, so that the CPU baseline in this section is \PepperOLshort on the CPU, not \OpenLoops. We compare three configurations of the node: a CPU-only run with 48 independent instances, one per physical core; a GPU run with a single instance on one CPU core and one GPU; and a full-node run, in which each GPU is driven by one instance while the remaining 46 cores run the CPU version, with every instance pinned to its own physical core. Each run lasts a fixed time of 300\,s, or 600\,s for $gg\to gggg$ and $d\bar d\to gggg$, after which all instances finish their current batch and report their exact number of events. In the full-node runs, the GPU instances are stopped first and the CPU instances only afterwards, so that each run ends with a stretch in which the GPUs are already idle and only the CPU instances work. This stretch amounts to 2--7\,\% of the run for most processes, but to 16--18\,\% for $gg\to gggg$, where a single CPU batch of 15 events takes about 52\,s. Without it, the full node would take about 4.8\,ms per event for $gg\to gggg$ instead of the measured 5.6\,ms. Every configuration is repeated three times, in shuffled order, and the repetitions agree within 0.1--2.4\,\%.

The power draw of the whole system is read out through the baseboard management controller every 5\,s, and that of the GPUs every 0.1\,s. Since the coarser sampling aliases with the periodic load of the GPUs, the GPU energy is computed from the finer samples, and the energy of the rest of the system from the difference of the two. We integrate the power draw from the start of each run until the last instance finishes and divide the resulting energy by the number of weighted events. Idle components draw a sizeable amount of power: about 45\,W for each GPU and 340\,W for the rest of the system. For the CPU-only run we therefore subtract the idle power of both GPUs, and for the GPU run that of the unused second GPU. For the GPU run we also give a variant in which the idle power of the host is subtracted as well, assuming that the other 47 cores are used for other work. The two variants thus bracket the energy attributable to the GPU run between an exclusive and a shared use of the node. Nothing is subtracted for the full node.

\Cref{fig:energy:gg} shows the results for the purely gluonic processes, and \cref{fig:app:energy} those for the processes with quarks. As for the speed-ups of \cref{sec:performance:speedups}, the advantage of the GPU grows with the multiplicity, in both duration and energy per event. For the $2\to4$ processes, a single A100 is 2.1--7.3 times faster than the 48 CPU cores and needs 2.7--7.6 times less energy per event, with the highest factors for $gg\to gggg$. For the $2\to2$ processes with quarks, the order is reversed: the A100 is 4--8 times slower and needs 2.9--5.8 times more energy. The GPU overtakes the CPU cores already at $2\to2$ for the purely gluonic processes, at $2\to3$ for the $d\bar d$ and only at $2\to4$ for the $dd$ initial state, the same ordering as in the comparison with the CPU socket in \cref{sec:performance:speedups}.

At low multiplicity, the GPU run is limited by its single host core, which is fully loaded while the GPU is mostly idle: the GPU utilisation rises from about 5\,\% for $dd\to dd$ to 91\,\% for $gg\to gggg$.
This is the host-side bottleneck found in the end-to-end analysis of \cref{sec:performance:speedups}.
The host also dominates the energy budget of the GPU run, drawing about 410\,W compared with 100--275\,W for the active A100. If the idle power of the host is attributed to other work, the GPU run becomes the more energy-efficient option for all processes except $dd\to dd$.

The full node, which puts the otherwise idle cores to use, is the fastest configuration for all processes, 1.2--13 times faster than the 48 CPU cores alone.
Since the host power then serves useful work, its energy per event is below that of the GPU run without subtraction of the host idle power, and at or below that of the CPU-only run for all processes except $dd\to dd$. Combining both GPUs with the remaining CPU cores is thus the most efficient use of a heterogeneous node, both in throughput and in energy.

\section{Conclusions}
\label{sec:conclusions}
We have presented the first portable implementation of the loop-numerator construction of the original open-loop algorithm in \OpenLoops. Within the \Pepper framework, we apply it to one-loop corrections to two-, three- and four-jet production in massless QCD. The implementation exploits the separation of the numerator construction, steps (a)--(d) of \cref{sec:theory:blocks}, from the reduction. The numerator construction is a fixed sequence of double-precision operations without kinematics-dependent branching, and is therefore well suited to parallel execution.

The process-specific \OpenLoops sources are translated automatically into \Kokkos kernels for the \Pepper event generator. This allows us to use the same codebase across all supported architectures. The implementation already supports all massless QCD processes available in \OpenLoops, and the method extends to the full Standard Model once the corresponding library and vertex routines are ported.

We developed two implementations: a native port, which reproduces the \OpenLoops code operation by operation, and an improved implementation, which reduces the memory footprint and fuses and groups dressing steps to expose additional parallelism. Both agree with \OpenLoops at the level expected from double-precision rounding on four GPUs from two vendors, and neither shows additional numerical instability in the tested soft and collinear limits.
The reordering of operations in the improved implementation mainly redistributes rounding errors and changes the accuracy with respect to a quadruple-precision reference only marginally.

On an NVIDIA H100, the improved implementation evaluates the numerator up to 420 times faster than \OpenLoops on a single CPU core. Its advantage over the native implementation grows with the multiplicity.
Across GPUs, the device-only throughput tracks memory bandwidth more closely than peak double-precision throughput, as expected for a numerator recursion limited by memory traffic. Hence even GPUs with modest double-precision throughput yield sizeable speed-ups.
End to end, the picture depends on the multiplicity. For the simplest processes, the host-side contraction with fake tensor integrals limits the throughput. The memory transfer takes only a small fraction of the time. With increasing multiplicity, the numerator construction accounts for a growing share of the time, and the end-to-end speed-up  of the H100 over \OpenLoops on single CPU core rises to 330 for $gg\to gggg$.
The same pattern holds against \OpenLoops on all 95 available cores of a CPU socket. A single H100 evaluates the numerator faster for all processes. End to end, it is ahead at high multiplicity, by up to a factor of 7.5, and behind at low multiplicity.

We also studied the throughput and energy consumption of a complete node with 48 CPU cores and two NVIDIA A100 GPUs and found the same dependence on multiplicity. At high multiplicities, a single A100 reduces the energy per event by a factor 7.6 relative to \PepperOLshort on all 48 cores. For the simplest processes with quarks, where the single host core limits the GPU run, the CPU cores remain more energy-efficient when the GPU run includes the idle power of the host. Combining both GPUs with the remaining CPU cores yields the highest throughput for all processes. The energy per event is at or below that of the CPU-only run in all cases except the simplest.

The next step is to extend the accelerated numerator construction to the full Standard Model for both QCD and electroweak corrections, and to benchmark the complete one-loop calculation with the tensor-integral reduction performed on the host by \Otter within \OpenLoops~3.
Since the host-side stage limits the throughput at low multiplicity, and a full reduction will add to its cost, the tensor-integral reduction itself will have to be accelerated eventually.
This is considerably harder than accelerating the numerator construction. A numerically stable reduction relies on kinematics-dependent branching and, for some phase-space points, on higher-precision arithmetic, neither of which maps naturally onto GPUs. The scalar master integrals, in contrast, are already available on GPUs through a \Kokkos port of \QCDLoop~\cite{Barik:2026twt}. Together, these steps lead towards hardware-accelerated NLO and NNLO event generation for the HL-LHC.

\section*{Acknowledgements}
\addcontentsline{toc}{section}{Acknowledgements}

We thank Albert ``Bruno'' Borbely for providing the energy-measurement setup used in \cref{sec:performance:energy_consumption} and submitting our workloads, Robin Hofsaess for discussions on the reliability of CPU and GPU energy measurements on a single node, Max Knobbe for help with the phase-space parametrisation of the soft and collinear limits, and František Stloukal for discussions on floating-point arithmetic. This work used computing equipment funded by the Research Capital Investment Fund (RCIF) provided by UKRI, and partially funded by the UCL Cosmoparticle Initiative. We acknowledge the EuroHPC Joint Undertaking for awarding this project access to the EuroHPC supercomputer LUMI, hosted by CSC (Finland) and the LUMI consortium through a EuroHPC Development Access call. J.~L.~was  supported by the Science and Technology Facilities Council (STFC) under the Consolidated Grants ST/T00102X/1 and ST/C004242/1 (UKRI4242). The work done by Y.~Z.~is supported by the Eric \& Wendy Schmidt Fund for Strategic Innovation through the CERN Next Generation Triggers project (grant agreement SIF-2023-004). Y.~Z.~was supported by the STFC UCL Centre for Doctoral Training in Data Intensive Science (grant ST/W00674X/1), departmental and partner contributions.

We acknowledge the use of the AI coding assistant Claude Code (Anthropic), with the Claude Opus~5.5 model to help identify and implement the optimisations of the device code described in \cref{sec:accelerated}, and to review and revise the text of this paper.
All AI-assisted contributions were checked by the authors, who take full responsibility for the content of this paper.
\appendix
\section{Node-level results for the \texorpdfstring{$dd$ and $d\bar d$}{dd and d-dbar} initial states}
\label{app:energy}
\begin{figure}[htbp]
  \centering
  \begin{subfigure}{0.49\textwidth}
    \includegraphics[width=\textwidth]{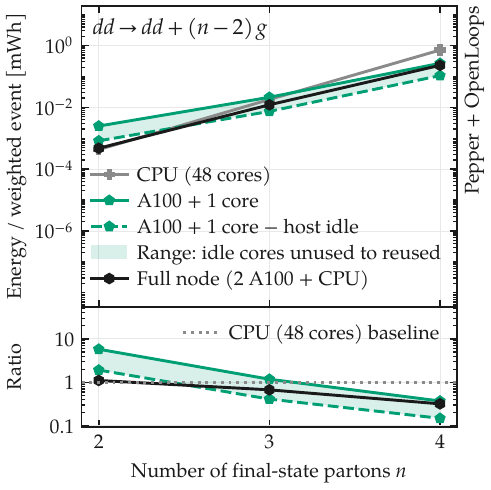}
    \caption{Energy per weighted event, $dd\to dd+(n-2)\,g$}
    \label{fig:app:energy:dd:energy}
  \end{subfigure}\hfill
  \begin{subfigure}{0.49\textwidth}
    \includegraphics[width=\textwidth]{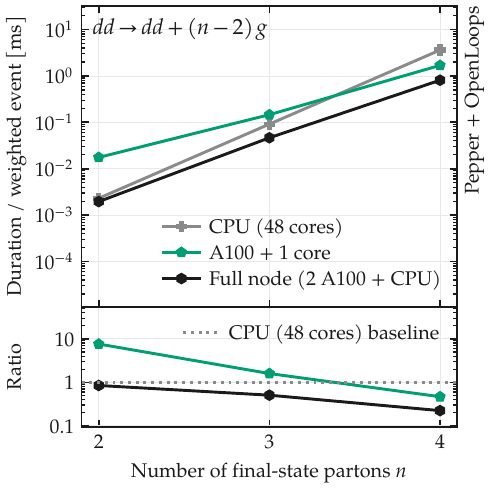}
    \caption{Duration per weighted event, $dd\to dd+(n-2)\,g$}
    \label{fig:app:energy:dd:duration}
  \end{subfigure}

  \vspace{1em}
  \begin{subfigure}{0.49\textwidth}
    \includegraphics[width=\textwidth]{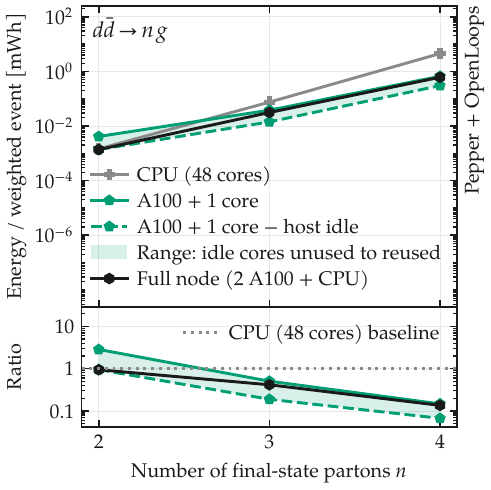}
    \caption{Energy per weighted event, $d\bar d\to n\,g$}
    \label{fig:app:energy:ddbar:energy}
  \end{subfigure}\hfill
  \begin{subfigure}{0.49\textwidth}
    \includegraphics[width=\textwidth]{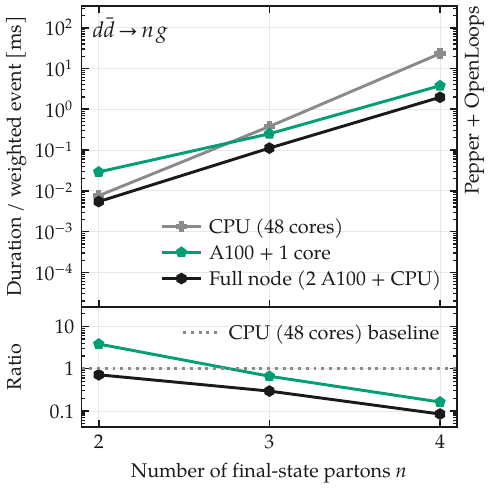}
    \caption{Duration per weighted event, $d\bar d\to n\,g$}
    \label{fig:app:energy:ddbar:duration}
  \end{subfigure}
  \caption{As \cref{fig:energy:gg}, but for the process families $dd\to dd+(n-2)\,g$ (top) and $d\bar d\to n\,g$ (bottom).}
  \label{fig:app:energy}
\end{figure}

The energy consumption and duration per weighted event for the process families $dd\to dd+(n-2)\,g$ and $d\bar d\to n\,g$ are shown in \cref{fig:app:energy}, measured as described in \cref{sec:performance:energy_consumption}. As for the purely gluonic processes, the advantage of the GPU grows with the multiplicity. For the $2 \to 2$ processes with quarks, however, a single A100 is slower than the 48 CPU cores and uses more energy per event. Subtracting the idle power of the host reverses the energy comparison only for $d\bar{d}\to gg$. For $dd\to ddg$ the A100 still takes 1.6 times as long per event and uses 1.18 times as much energy as the CPU-only run before the subtraction of the host idle power. The reasons, namely the limitation by the single host core and the power draw of the otherwise idle host, are discussed in \cref{sec:performance:energy_consumption}.
\clearpage
\bibliographystyle{JHEP}
\bibliography{references}
\end{document}